%% file: main.tex
\pdfoutput=1
\documentclass[journal]{IEEEtran}

\usepackage{fix-cm}
\usepackage{cite}
\usepackage{amsmath,amssymb,amsfonts,amsthm}
\usepackage{array}
\usepackage{booktabs}
\usepackage{tabularray}
\UseTblrLibrary{booktabs}
\usepackage{graphicx}
\usepackage{microtype}
\usepackage[caption=false,font=footnotesize]{subfig}
\usepackage[ruled,vlined,linesnumbered]{algorithm2e}
\usepackage{textcomp}
\usepackage{xcolor}
\usepackage[hyphens]{url}
\usepackage[hidelinks]{hyperref}
\usepackage[acronym]{glossaries}
\glsdisablehyper
\usepackage{cleveref}
\crefname{figure}{Fig.}{Figs.}
\Crefname{figure}{Fig.}{Figs.}
\crefname{equation}{Eq.}{Eqs.}
\Crefname{equation}{Eq.}{Eqs.}
\crefname{table}{Table}{Tables}
\Crefname{table}{Table}{Tables}
\usepackage{siunitx}
\usepackage{xspace}

\DeclareSIUnit[quantity-product = ]\percent{\%}

\graphicspath{{figures/}}
\renewcommand{\scriptsize}{\fontsize{7.15}{8}\selectfont}
\DeclareMathSizes{10}{10}{7.15}{7.1}
\DeclareMathSizes{8}{8}{7.15}{7.1}
\DeclareMathSizes{7.15}{7.15}{7.1}{7.1}
\SetAlgoNlRelativeSize{0}
\AddToHook{env/table/begin}{\let\footnotesize\small}
\AddToHook{env/table*/begin}{\let\footnotesize\small}
\input{metadata}
\hypersetup{
  pdftitle={Vernier: Microbenchmark-Driven Calibration for Coupled GPU Timing-Power Simulators},
  pdfauthor={Yunxiang He, Quanyu Chen, and Xin Lou}
}
\input{macros}
\input{generated/metrics}

\begin{document}
\raggedbottom
\bstctlcite{IEEEexample:BSTcontrol}

\title{\PaperTitle}
\PaperAuthors

\maketitle

\begin{abstract}
GPU simulators calibrated against aggregate application totals can hide opposing timing errors, misorder memory-access energies, and select inefficient operating points. Because microarchitectural subsystems are tightly coupled, revising one mechanism can also trigger hours of full-suite regression testing. We present \SysName{}, a microbenchmark-driven framework that calibrates coupled timing and power simulators without fitting applications. Paired microbenchmarks isolate timing mechanisms via independent excitation, \PowerName{} fits physically ordered per-event energies under each platform's supply-rail scope, and a dependency graph with a static opcode filter restricts verification to affected workloads. Across five commercial GPUs (A100, RTX~3090~Ti, RTX~4090, RTX~5090, and AGX Thor), \SysName{} achieves \SIrange{\MetricTimingLow}{\MetricTimingHigh}{\percent} offset-corrected per-kernel timing \gls{mape} and cuts pairwise inversions from \SIrange{\MetricInversionsRateLow}{\MetricInversionsRateHigh}{\percent} to \SI{\MetricInversionsRateVernier}{\percent} on the \MetricClassicApps-application RTX~3090~Ti subset (\SI{\MetricAHundredInversionsRateVernier}{\percent} on A100). Full-simulation power \gls{mape} stays within \SIrange{\MetricPowerLow}{\MetricPowerHigh}{\percent} (including \SI{\MetricThorMultiPower}{\percent} board-input error on AGX Thor), recovering \SIrange{\MetricDseHvLow}{\MetricDseHvHigh}{\percent} of measured energy--latency hypervolume. Selective replay compresses microbenchmark verification across \MetricRtxFourZeroRevisions{} RTX~4090 revisions to \SI{\MetricRtxFourZeroSliceMinutes}{\minute} ($\MetricRtxFourZeroSpeedup\times$ over extrapolated full replay) and speeds measured application replay by $\MetricRtxThreeZeroSpeedup\times$.
\end{abstract}

\glsresetall

\begin{IEEEkeywords}
GPU simulation, cycle-level calibration, error cancellation, power modeling, Pareto-front accuracy, design space exploration, unified-memory SoC
\end{IEEEkeywords}

\input{sections/01-introduction}
\input{sections/02-related-work}
\input{sections/03-overview}
\input{sections/04-calibration-theory}
\input{sections/05-power-pareto}
\input{sections/06-dependency-slicing}
\input{sections/07-methodology}
\input{sections/08-evaluation}
\input{sections/09-conclusion}

\bibliographystyle{IEEEtran}
\bibliography{references}

\end{document}

%% file: metadata.tex
\newcommand{\PaperTitle}{%
  Vernier: Microbenchmark-Driven Calibration for Coupled GPU Timing--Power Simulators%
}

\newcommand{\PaperAuthors}{%
  \author{Yunxiang~He, Quanyu~Chen, and Xin~Lou%
  \thanks{The authors are with the School of Information Science and Technology, ShanghaiTech University, Shanghai 201210, China (\mbox{e-mail:} \{heyx2025, chenqy2026, louxin\}@shanghaitech.edu.cn). Corresponding author: Xin~Lou.}%
  }%
}

%% file: macros.tex
\newcommand{\SysName}{\textup{Vernier}\xspace}
\newcommand{\PowerName}{\textup{Vernier-Power}\xspace}

\newtheorem{proposition}{Proposition}
\newtheorem{lemma}{Lemma}
\newtheorem{corollary}{Corollary}
\newtheorem{remark}{Remark}

\newcommand{\Real}{\mathbb{R}}
\newcommand{\NullSpace}[1]{\mathcal{N}\!\left(#1\right)}
\newcommand{\Sign}{\operatorname{sign}}
\newcommand{\DepGraph}{\mathcal{G}=(\mathcal{V},\mathcal{E})}

\newacronym{gpu}{GPU}{graphics processing unit}
\newacronym{dse}{DSE}{design space exploration}
\newacronym{eda}{EDA}{electronic design automation}
\newacronym{sm}{SM}{streaming multiprocessor}
\newacronym{cta}{CTA}{cooperative thread array}
\newacronym{gpc}{GPC}{graphics processing cluster}
\newacronym{mape}{MAPE}{mean absolute percentage error}
\newacronym{medape}{MedAPE}{median absolute percentage error}
\newacronym{dvfs}{DVFS}{dynamic voltage and frequency scaling}
\newacronym{edp}{EDP}{energy--delay product}
\newacronym[longplural={systems-on-chip}]{soc}{SoC}{system-on-chip}
\newacronym{ncu}{NCU}{NVIDIA Nsight Compute}
\newacronym{ptx}{PTX}{parallel thread execution}
\newacronym{sass}{SASS}{streaming assembler}
\newacronym{sfu}{SFU}{special function unit}
\newacronym{gcc}{GCC}{GPC constant cache}
\newacronym{idc}{IDC}{indexed constant cache}
\newacronym{imc}{IMC}{immediate constant cache}
\newacronym{clc}{CLC}{cluster launch control}
\newacronym{adrs}{ADRS}{average distance from reference set}
\newacronym{emc}{EMC}{external memory controller}
\newacronym{ape}{APE}{absolute percentage error}
\newacronym{ecdf}{ECDF}{empirical cumulative distribution function}
\newacronym{tma}{TMA}{tensor memory accelerator}
\newacronym{nvml}{NVML}{NVIDIA Management Library}
\newacronym{nvbit}{NVBit}{NVIDIA Binary Instrumentation Tool}
\newacronym{raw}{RAW}{read-after-write}
\newacronym{hv}{HV}{hypervolume}
\newacronym{ipc}{IPC}{instructions per cycle}
\newacronym{ols}{OLS}{ordinary least squares}
\newacronym{nnls}{NNLS}{non-negative least squares}
\newacronym{gemm}{GEMM}{general matrix multiplication}
\newacronym{l1d}{L1D}{L1 data cache}

%% file: generated/metrics.tex
\newcommand{\MetricApeHitBand}{10}
\newcommand{\MetricGPowerLiteratureError}{27}
\newcommand{\MetricGccAddedSectors}{32}
\newcommand{\MetricGccChainLong}{4}
\newcommand{\MetricGccChainMiddle}{2}
\newcommand{\MetricGccChainShort}{1}
\newcommand{\MetricGccFillWidth}{256}
\newcommand{\MetricMicrobenchCountHigh}{1079}
\newcommand{\MetricMicrobenchCountLow}{390}
\newcommand{\MetricThorHmmaFinalApe}{1.53}
\newcommand{\MetricThorHmmaInitialApe}{292.5}
\newcommand{\MetricThorHmmaInterval}{8}
\newcommand{\MetricThorHmmaLatency}{20}
\newcommand{\MetricThorHmmaPriorLatency}{32}
\newcommand{\MetricThorOffChipBias}{-102}
\newcommand{\MetricThorOnChipBias}{+119}
\newcommand{\MetricThorSharedBroadcast}{0.50}
\newcommand{\MetricThorSharedBroadcastPrior}{0.25}
\newcommand{\MetricThorSharedBroadcastWidth}{128}
\newcommand{\MetricAHundredTempDelta}{+4.96}
\newcommand{\MetricRtxThreeZeroTempDelta}{-2.88}
\newcommand{\MetricRtxFourZeroTempDelta}{+3.14}
\newcommand{\MetricBlackwellTempDelta}{-0.91}
\newcommand{\MetricThorAllRmse}{5.41}
\newcommand{\MetricThorDutyOne}{8.492}
\newcommand{\MetricThorDutyDelta}{+0.002}
\newcommand{\MetricThorTempDelta}{+0.02}
\newcommand{\MetricThorMultiRmse}{6.43}
\newcommand{\MetricThorMultiRho}{0.903}
\newcommand{\MetricThorFixedRmse}{2.31}
\newcommand{\MetricThorFixedRho}{0.984}
\newcommand{\MetricThorFixedPower}{4.88}
\newcommand{\MetricThorTempHvDelta}{-1.38}
\newcommand{\MetricDutyHvDelta}{0.00}
\newcommand{\MetricRtxThreeZeroOrderedDvfs}{4.02}
\newcommand{\MetricRtxThreeZeroUnorderedDvfs}{3.99}
\newcommand{\MetricAHundredOrderedDvfs}{11.75}
\newcommand{\MetricAHundredUnorderedDvfs}{11.96}
\newcommand{\MetricFwExcluded}{255}
\newcommand{\MetricAHundredNoFwMape}{8.48}
\newcommand{\MetricAHundredNoFwLaunches}{289}
\newcommand{\MetricRtxThreeZeroNoFwMape}{10.78}
\newcommand{\MetricRtxThreeZeroNoFwLaunches}{289}
\newcommand{\MetricRtxFourZeroNoFwMape}{9.32}
\newcommand{\MetricRtxFourZeroNoFwLaunches}{291}
\newcommand{\MetricBlackwellNoFwMape}{10.80}
\newcommand{\MetricBlackwellNoFwLaunches}{289}
\newcommand{\MetricThorNoFwMape}{10.36}
\newcommand{\MetricThorNoFwLaunches}{277}
\newcommand{\MetricAsDefaultRawNoLaunch}{57.59}
\newcommand{\MetricAsDefaultOffsetRaw}{62.48}
\newcommand{\MetricAsTwoRawPairedKernel}{11.00}
\newcommand{\MetricAsTwoRawPairedApp}{19.94}
\newcommand{\MetricAsTwoRawPairedInversions}{12}
\newcommand{\MetricBlackwellStencilFreqDropLow}{1.47}
\newcommand{\MetricBlackwellStencilFreqDropHigh}{5.00}
\newcommand{\MetricBlackwellStencilFreqTol}{15}
\newcommand{\MetricRtxThreeZeroLiteratureCommonNcu}{14.82}
\newcommand{\MetricOlsNodFittedNegatives}{5}
\newcommand{\MetricOlsAHundredFittedNegatives}{4}
\newcommand{\MetricNnlsOptViolations}{2}
\newcommand{\MetricThorNcuSystemMemReadMb}{9.46}
\newcommand{\MetricThorNcuSystemMemWriteMb}{9.48}
\newcommand{\MetricThorCancellationApprox}{2.5}
\newcommand{\MetricAOneHundredSpanLow}{1.35}
\newcommand{\MetricAOneHundredSpanHigh}{871}
\newcommand{\MetricThorPnineFiveApe}{18.8}
\newcommand{\MetricRtxThreeZeroPnineFiveApe}{28.0}
\newcommand{\MetricRtxFourZeroPnineFiveApe}{25.5}
\newcommand{\MetricFullReplayPerRevMin}{88}
\newcommand{\MetricRtxThreeZeroAppReplayFullSec}{2587}
\newcommand{\MetricRtxThreeZeroAppReplaySliceSec}{1420}
\newcommand{\MetricAccelWattchFermiPriorErr}{9.2}
\newcommand{\MetricAccelWattchOnesPriorErr}{14.8}
\newcommand{\MetricAOneHundredNcuReuse}{36}
\newcommand{\MetricRtxThreeZeroNcuReuse}{69}
\newcommand{\MetricRtxFourZeroNcuReuse}{36}
\newcommand{\MetricBlackwellNcuReuse}{36}
\newcommand{\MetricAHundredKernel}{7.56}
\newcommand{\MetricRtxThreeZeroKernel}{7.80}
\newcommand{\MetricRtxFourZeroKernel}{6.23}
\newcommand{\MetricAsLaunchCycles}{5000}
\newcommand{\MetricAsClock}{1410}
\newcommand{\MetricAsLaunchTime}{3.55}
\newcommand{\MetricAHundredOffset}{0.76}
\newcommand{\MetricAsDefaultRaw}{33.33}
\newcommand{\MetricAsDefaultAdjusted}{50.17}
\newcommand{\MetricRidgeDeviation}{100}
\newcommand{\MetricRidgeResidual}{4}
\newcommand{\MetricRidgeLambda}{16}
\newcommand{\MetricRtxFourZeroPrimaryRaw}{29.79}
\newcommand{\MetricTimingLow}{6.2}
\newcommand{\MetricTimingHigh}{8.6}
\newcommand{\MetricRawMedianLow}{20.8}
\newcommand{\MetricRawMedianHigh}{43.3}
\newcommand{\MetricAdjustedMedianLow}{3.3}
\newcommand{\MetricAdjustedMedianHigh}{7.3}
\newcommand{\MetricTimingCeiling}{9}
\newcommand{\MetricAHundredApp}{9.75}
\newcommand{\MetricAppTimingLow}{5.87}
\newcommand{\MetricAppTimingHigh}{11.19}
\newcommand{\MetricAsOfficialApp}{37.07}
\newcommand{\MetricAsTunedApp}{35.23}
\newcommand{\MetricAsTunedKernel}{44.57}
\newcommand{\MetricAsAppImprovement}{3.6}
\newcommand{\MetricAsKernelImprovement}{5.6}
\newcommand{\MetricBaselineKernelImprovementLow}{1.7}
\newcommand{\MetricBaselineKernelImprovementHigh}{6.6}
\newcommand{\MetricPrimaryApps}{25}
\newcommand{\MetricPrimaryLaunches}{544}
\newcommand{\MetricThorPrimaryLaunches}{532}
\newcommand{\MetricEcdfLow}{78.1}
\newcommand{\MetricEcdfHigh}{83.9}
\newcommand{\MetricThorEcdfHit}{69.7}
\newcommand{\MetricRtxThreeZeroLaunchDelay}{595.3}
\newcommand{\MetricAsOneDefaultClock}{1132}
\newcommand{\MetricFwDefaultTime}{1718}
\newcommand{\MetricFwTunedTime}{1241}
\newcommand{\MetricFwMeasuredTime}{1965}
\newcommand{\MetricFwMatchedCycles}{1794}
\newcommand{\MetricFwTunedCycles}{1604}
\newcommand{\MetricPlottedInversionsMin}{10}
\newcommand{\MetricPlottedInversionsMax}{14}
\newcommand{\MetricAtaxTotalError}{-0.6}
\newcommand{\MetricAtaxFastError}{-20.1}
\newcommand{\MetricAtaxSlowError}{+11.8}
\newcommand{\MetricSradTotalError}{-6.4}
\newcommand{\MetricSradFastError}{-19.3}
\newcommand{\MetricSradSlowError}{+18.0}
\newcommand{\MetricClassicApps}{20}
\newcommand{\MetricClassicLaunches}{533}
\newcommand{\MetricClassicPairs}{190}
\newcommand{\MetricInversionsLow}{10}
\newcommand{\MetricInversionsHigh}{16}
\newcommand{\MetricInversionsVernier}{1}
\newcommand{\MetricRawInversionsVernier}{3}
\newcommand{\MetricInversionsRateLow}{5.3}
\newcommand{\MetricInversionsRateHigh}{8.4}
\newcommand{\MetricInversionsRateVernier}{0.5}
\newcommand{\MetricRtxThreeZeroRawPairedKernel}{19.54}
\newcommand{\MetricRtxThreeZeroRawPairedApp}{10.08}
\newcommand{\MetricAHundredPairs}{300}
\newcommand{\MetricAHundredAsInversionsLow}{28}
\newcommand{\MetricAHundredAsInversionsHigh}{30}
\newcommand{\MetricAHundredInversionsVernier}{14}
\newcommand{\MetricAHundredAsInversionsRateLow}{9.3}
\newcommand{\MetricAHundredAsInversionsRateHigh}{10.0}
\newcommand{\MetricAHundredInversionsRateVernier}{4.7}
\newcommand{\MetricNewArchInversionsLow}{6}
\newcommand{\MetricNewArchInversionsHigh}{7}
\newcommand{\MetricFiveGpuRhoLow}{0.980}
\newcommand{\MetricFiveGpuRhoHigh}{0.998}
\newcommand{\MetricPowerLow}{9.32}
\newcommand{\MetricPowerHigh}{12.60}
\newcommand{\MetricThorMultiPower}{10.30}
\newcommand{\MetricSharedXml}{43.48}
\newcommand{\MetricThorDutyBase}{8.490}
\newcommand{\MetricAHundredParetoPower}{12.60}
\newcommand{\MetricRtxThreeZeroPower}{10.62}
\newcommand{\MetricRtxFourZeroPower}{9.32}
\newcommand{\MetricThorVinPower}{8.49}
\newcommand{\MetricThorCpuPower}{2.68}
\newcommand{\MetricThorFiveVoltPower}{2.86}
\newcommand{\MetricWarmLTwoPower}{4.02}
\newcommand{\MetricBlackwellPower}{10.70}
\newcommand{\MetricAHundredParetoPoints}{54}
\newcommand{\MetricRtxThreeZeroPowerPoints}{90}
\newcommand{\MetricRtxFourZeroPowerPoints}{54}
\newcommand{\MetricThorPowerPoints}{216}
\newcommand{\MetricBlackwellPowerPoints}{54}
\newcommand{\MetricRtxThreeZeroLiteratureMeasuredPoints}{18}
\newcommand{\MetricRtxThreeZeroLiteratureSimPoints}{12}
\newcommand{\MetricRtxFourZeroLiteratureMeasuredPoints}{13}
\newcommand{\MetricAHundredSimGemmPower}{7.85}
\newcommand{\MetricAHundredSimStencilPower}{18.53}
\newcommand{\MetricRtxThreeZeroLiteratureMeasured}{13.57}
\newcommand{\MetricRtxThreeZeroLiteratureSim}{17.09}
\newcommand{\MetricRtxFourZeroLiteratureMeasured}{14.16}
\newcommand{\MetricLiteratureKernelsLow}{25}
\newcommand{\MetricLiteratureKernelsHigh}{26}
\newcommand{\MetricRtxThreeZeroGemmPower}{11.25}
\newcommand{\MetricRtxThreeZeroStencilPower}{9.83}
\newcommand{\MetricRtxFourZeroGemmPower}{7.30}
\newcommand{\MetricRtxFourZeroStencilPower}{11.85}
\newcommand{\MetricRtxFourZeroStencilTime}{17.14}
\newcommand{\MetricBlackwellMeasGemmPower}{5.51}
\newcommand{\MetricBlackwellMeasStencilPower}{19.50}
\newcommand{\MetricBlackwellSimGemmPower}{9.10}
\newcommand{\MetricBlackwellSimStencilPower}{12.70}
\newcommand{\MetricBlackwellGemmBias}{+5.01}
\newcommand{\MetricBlackwellStencilBias}{+19.50}
\newcommand{\MetricThorVinPowerRho}{0.928}
\newcommand{\MetricThorGpuPowerRho}{0.919}
\newcommand{\MetricRtxFourZeroMeasuredBias}{14.35}
\newcommand{\MetricRtxFourZeroSimBias}{7.69}
\newcommand{\MetricThorCpuMeasuredPower}{67.31}
\newcommand{\MetricThorFiveVoltMeasuredPower}{90.12}
\newcommand{\MetricThorVinMeasuredPower}{35.54}
\newcommand{\MetricThorFiveVoltPowerRho}{0.554}
\newcommand{\MetricThorNcuReferencePoints}{191}
\newcommand{\MetricThorGemvPowerFone}{0.828}
\newcommand{\MetricThorGemvEnergyFone}{0.857}
\newcommand{\MetricThorGemvRegret}{4.39}
\newcommand{\MetricThorGemvGpuEnergyFone}{1.000}
\newcommand{\MetricRtxFourZeroLiteratureSimPoints}{10}
\newcommand{\MetricRtxFourZeroLiteratureGPowerTotal}{25}
\newcommand{\MetricRtxFourZeroLiteratureCommonNcu}{11.08}
\newcommand{\MetricRtxFourZeroLiteratureSim}{12.52}
\newcommand{\MetricBlackwellStencilRegret}{45.50}
\newcommand{\MetricBlackwellStencilHv}{92.5}
\newcommand{\MetricBlackwellStencilFone}{0.000}
\newcommand{\MetricBlackwellStencilTick}{2.049}
\newcommand{\MetricBlackwellStencilClockRelaxed}{19}
\newcommand{\MetricBlackwellStencilTotal}{24}
\newcommand{\MetricBlackwellStencilClockMin}{94}
\newcommand{\MetricBlackwellNcuCore}{1492}
\newcommand{\MetricBlackwellNcuMemory}{13801}
\newcommand{\MetricBlackwellStencilCancelR}{-0.977}
\newcommand{\MetricWarpHigh}{0.77}
\newcommand{\MetricLoneReadLow}{0.00}
\newcommand{\MetricLoneReadHigh}{0.58}
\newcommand{\MetricLoneHitLow}{0.63}
\newcommand{\MetricLoneHitHigh}{10.10}
\newcommand{\MetricLtwoReadLow}{0.30}
\newcommand{\MetricLtwoReadHigh}{2.42}
\newcommand{\MetricDramWriteLow}{95.52}
\newcommand{\MetricDramWriteHigh}{100.0}
\newcommand{\MetricNsysIpcLow}{6.04}
\newcommand{\MetricNsysIpcHigh}{12.45}
\newcommand{\MetricNcuIpcLow}{13.02}
\newcommand{\MetricNcuIpcHigh}{28.27}
\newcommand{\MetricWarpMedian}{0.00}
\newcommand{\MetricLoneWrite}{0.00}
\newcommand{\MetricAHundredLtwoRead}{1.97}
\newcommand{\MetricWarpPairsLow}{57}
\newcommand{\MetricWarpPairsHigh}{546}
\newcommand{\MetricNcuIpcPairsLow}{1}
\newcommand{\MetricNcuIpcPairsHigh}{54}
\newcommand{\MetricRtxThreeZeroNcuIpcPairs}{1}
\newcommand{\MetricDramAdaPositive}{26}
\newcommand{\MetricDramBlackwellPositive}{101}
\newcommand{\MetricNcuIpcMinimumTime}{20}
\newcommand{\MetricSradAHundredWarp}{38.5}
\newcommand{\MetricSradBlackwellWarp}{30.8}
\newcommand{\MetricThorBwHoldoutMib}{96}
\newcommand{\MetricThorBwSimRatio}{74.05}
\newcommand{\MetricThorBwHwRatio}{72.59}
\newcommand{\MetricThorBwDiff}{+1.46}
\newcommand{\MetricThorBwMatchedMax}{13.33}
\newcommand{\MetricThorBwScreeningMax}{16.97}
\newcommand{\MetricThorBwWriteSlowdown}{2.38}
\newcommand{\MetricThorBwWriteBound}{1.82}
\newcommand{\MetricThorBwWriteCores}{12}
\newcommand{\MetricPowerTwoByTwoPoints}{139}
\newcommand{\MetricPowerMeasuredBoth}{10.61}
\newcommand{\MetricPowerSimEvents}{10.78}
\newcommand{\MetricPowerSimBoth}{9.81}
\newcommand{\MetricPowerEventsDelta}{+0.16}
\newcommand{\MetricOlsNodNegatives}{6}
\newcommand{\MetricOlsAHundredNegatives}{5}
\newcommand{\MetricOlsNodValid}{10}
\newcommand{\MetricOlsNodTotal}{13}
\newcommand{\MetricOlsAHundredValid}{0}
\newcommand{\MetricOlsAHundredTotal}{19}
\newcommand{\MetricNnlsInversions}{3}
\newcommand{\MetricNnlsNodMape}{7.71}
\newcommand{\MetricVernierNodMape}{6.63}
\newcommand{\MetricNnlsAHundredMape}{13.30}
\newcommand{\MetricVernierAHundredMape}{11.75}
\newcommand{\MetricAHundredGemmPoints}{30}
\newcommand{\MetricRtxThreeZeroGemmPoints}{50}
\newcommand{\MetricRtxFourZeroStencilPoints}{24}
\newcommand{\MetricThorGemmPoints}{80}
\newcommand{\MetricAHundredGemmFOne}{1.000}
\newcommand{\MetricRtxFourZeroStencilFOne}{0.000}
\newcommand{\MetricAHundredGemmFOneShort}{1.00}
\newcommand{\MetricRtxThreeZeroGemmFOneShort}{1.00}
\newcommand{\MetricAHundredGemmRegret}{0.00}
\newcommand{\MetricRtxFourZeroStencilRegret}{11.93}
\newcommand{\MetricRtxFourZeroStencilMeasuredRegret}{0.00}
\newcommand{\MetricThorGemmRegret}{0.00}
\newcommand{\MetricDseHvLow}{92.5}
\newcommand{\MetricDseHvHigh}{100.0}
\newcommand{\MetricThorGemmHv}{99.7}
\newcommand{\MetricRtxFourZeroStencilHvPct}{98.1}
\newcommand{\MetricThorHvLow}{99.2}
\newcommand{\MetricThorHvHigh}{100.0}
\newcommand{\MetricRtxThreeZeroPaddingSaved}{3.506}
\newcommand{\MetricRtxThreeZeroPaddingSimDelta}{-3.613}
\newcommand{\MetricRtxThreeZeroPaddingPowerBefore}{167.3}
\newcommand{\MetricRtxThreeZeroPaddingPowerAfter}{174.0}
\newcommand{\MetricRtxThreeZeroPaddingTimeBefore}{221.1}
\newcommand{\MetricRtxThreeZeroPaddingTimeAfter}{192.5}
\newcommand{\MetricThorJaccardLow}{0.20}
\newcommand{\MetricThorJaccardHigh}{0.29}
\newcommand{\MetricThorLowOverlapFamilies}{4}
\newcommand{\MetricThorZeroRegretFamilies}{4}
\newcommand{\MetricThorTotalFamilies}{5}
\newcommand{\MetricThorPenaltyLow}{+11.9}
\newcommand{\MetricThorPenaltyHigh}{+27.5}
\newcommand{\MetricThorGemmPenalty}{+19.4}
\newcommand{\MetricThorUmRawBefore}{23.00}
\newcommand{\MetricThorUmRawAfter}{16.94}
\newcommand{\MetricThorUmAdjustedBefore}{10.44}
\newcommand{\MetricThorUmAdjustedAfter}{24.03}
\newcommand{\MetricThorUmPaired}{530}
\newcommand{\MetricThorUmCalBefore}{25.92}
\newcommand{\MetricThorUmCalAfter}{17.18}
\newcommand{\MetricThorUmDoseBefore}{44.75}
\newcommand{\MetricThorUmDoseAfter}{11.10}
\newcommand{\MetricConstSfuInitial}{18.94}
\newcommand{\MetricConstSfuExposed}{32.65}
\newcommand{\MetricConstSfuConverged}{7.16}
\newcommand{\MetricAdaRawInitial}{10.62}
\newcommand{\MetricAdaRawExposed}{14.88}
\newcommand{\MetricAdaRawConverged}{9.99}
\newcommand{\MetricAdaMatchedRaw}{28.89}
\newcommand{\MetricAdaMatchedAdjusted}{6.93}
\newcommand{\MetricIpolyLoo}{+1.29}
\newcommand{\MetricImcLoo}{+0.28}
\newcommand{\MetricRtxFourZeroRevisions}{27}
\newcommand{\MetricBlackwellFastRevisions}{16}
\newcommand{\MetricBlackwellAllRevisions}{22}
\newcommand{\MetricRtxFourZeroSpeedup}{119}
\newcommand{\MetricBlackwellFastSpeedup}{138}
\newcommand{\MetricRtxFourZeroSpeedupPrecise}{119.1}
\newcommand{\MetricBlackwellAllSpeedup}{23.2}
\newcommand{\MetricRtxThreeZeroSpeedup}{1.82}
\newcommand{\MetricRtxFourZeroFullHours}{39.60}
\newcommand{\MetricRtxFourZeroSliceMinutes}{19.95}
\newcommand{\MetricRtxFourZeroTotalMinutes}{36.5}
\newcommand{\MetricRtxFourZeroReplayCount}{234}
\newcommand{\MetricSliceMufuSkipped}{93}
\newcommand{\MetricSliceGccSkipped}{266}
\newcommand{\MetricSliceSfuSkipped}{93}
\newcommand{\MetricGraphOpcode}{11}
\newcommand{\MetricGraphGlobal}{6}
\newcommand{\MetricGraphTotal}{17}
\newcommand{\MetricFloydWarshallLaunches}{255}
\newcommand{\MetricRtxFourZeroPrimaryLaunches}{546}
\newcommand{\MetricBlackwellSectorDelay}{1138.3}
\newcommand{\MetricBlackwellByteDelay}{917.8}
\newcommand{\MetricBackwardIdentical}{88}
\newcommand{\MetricBackwardLaunches}{88}
\newcommand{\MetricGccLocalShort}{86}
\newcommand{\MetricGccLocalMiddle}{172}
\newcommand{\MetricGccLocalLong}{344}
\newcommand{\MetricGccRemoteShort}{225}
\newcommand{\MetricGccRemoteMiddle}{451}
\newcommand{\MetricGccRemoteLong}{947}
\newcommand{\MetricThorFlushColdCycles}{691.6}
\newcommand{\MetricThorFlushWarmCycles}{296.2}

%% file: sections/01-introduction.tex
\section{Introduction}
\label{sec:intro}

\begin{figure*}[t]
  \centering
  \includegraphics[width=\textwidth]{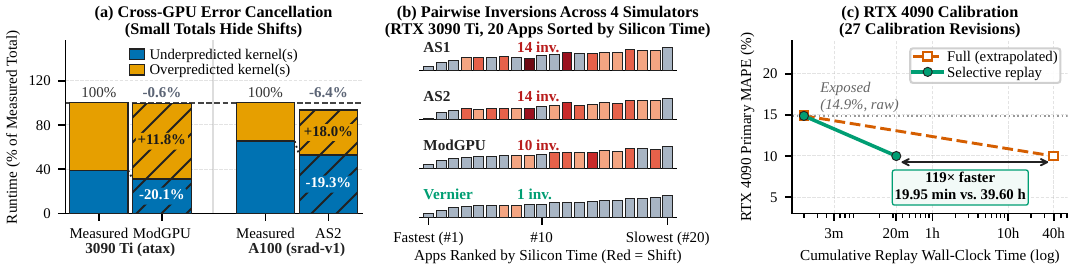}
  \caption{Calibration failure modes motivating \SysName{}. (a)~Opposing kernel biases in ModernGPU (ModGPU) on PolyBench \texttt{atax} (RTX~3090~Ti) and Accel-Sim~2.0 (AS2) on Rodinia \texttt{srad-v1} (A100). (b)~Offset-corrected runtime ordering across \MetricClassicApps{} apps (\MetricClassicPairs{} pairs, RTX~3090~Ti): Accel-Sim~1.0 (AS1) Default, AS2 Tuned (launch-subtracted), and ModGPU Tuned invert \MetricPlottedInversionsMin--\MetricPlottedInversionsMax{} pairs vs.\ \MetricInversionsVernier{} for \SysName{}. (c)~Across \MetricRtxFourZeroRevisions{} RTX~4090 calibration revisions, raw kernel error falls from \MetricAdaRawExposed\% to \MetricAdaRawConverged\%, while selective microbenchmark replay reduces verification time to \SI{\MetricRtxFourZeroSliceMinutes}{\minute} ($\MetricRtxFourZeroSpeedup\times$ faster than extrapolated full-suite replay).}
  \label{fig:motivation}
\end{figure*}

Modern \glspl{gpu} combine asynchronous tensor pipelines, partitioned multi-level caches, unified CPU--\gls{gpu} memory hierarchies, and multi-rail power budgets whose nonlinear interactions must be evaluated before tape-out. Operator predictors~\cite{neusight,energaizer} estimate fixed-device AI workloads, and domain-specific simulators~\cite{flashgpusim,gputilesim} target regular AI kernels; exploring arbitrary microarchitectural changes therefore relies on coupled cycle-level timing and architecture-level power simulators such as Accel-Sim~\cite{khairy2020accelsim,accelsim2,accelsimj2025}, the simulator of Huerta et al.~\cite{moderngpu2025} (hereafter ModernGPU), and AccelWattch~\cite{kandiah2021accelwattch}. Although these simulators already draw on targeted microbenchmarks alongside hardware specifications, their remaining parameters are still tuned or validated primarily against aggregate application totals and checked by full-suite re-simulation, which undermines both design-ranking fidelity and iteration speed.

In cycle-level timing simulation, high parameter dimensionality and coupled subsystems make error cancellation pervasive: errors cancel across kernels within one application, between on-chip caches and DRAM/LPDDR, between compute/\gls{sfu} pipelines and memory, or between launch overhead and kernel execution. In \Cref{fig:motivation}(a), ModernGPU predicts PolyBench \texttt{atax}~\cite{grauer2012polybench} on RTX~3090~Ti with \SI{\MetricAtaxTotalError}{\percent} total error even though its two kernels err by \SI{\MetricAtaxFastError}{\percent} and \SI[retain-explicit-plus=true]{\MetricAtaxSlowError}{\percent}; similarly, Accel-Sim~2.0 predicts Rodinia \texttt{srad-v1}~\cite{che2009rodinia} on A100 with \SI{\MetricSradTotalError}{\percent} total error despite \SI{\MetricSradFastError}{\percent} and \SI[retain-explicit-plus=true]{\MetricSradSlowError}{\percent} kernel biases. Aggregate totals thus cannot separate faithful modeling from accidental cancellation. When \gls{dse} changes an input size, implementation, or hardware parameter, shifted subsystem weights invert rankings: across \MetricClassicApps{} workloads on RTX~3090~Ti in \Cref{fig:motivation}(b), representative Accel-Sim~1.0, Accel-Sim~2.0, and ModernGPU configurations cause \MetricPlottedInversionsMin--\MetricPlottedInversionsMax{} pairwise inversions (\MetricInversionsLow--\MetricInversionsHigh{} across all offset-corrected baseline variants), whereas isolated calibration leaves a single inversion.

Pre-silicon selection also requires preserving 2-D energy--latency Pareto frontiers across platform classes, because power budgets and energy efficiency routinely determine whether a design is viable. Architecture-level power models such as AccelWattch~\cite{kandiah2021accelwattch} enforce only partial execution-unit energy ordering and validate only at fixed clocks (\Cref{sec:related-power}), whereas cross-device transfer and empirical models~\cite{gpower,powertrain2024} rely on measured application power or target-device tuning and cannot extrapolate to unfabricated microarchitectures. Moreover, on unified-memory \glspl{soc} such as AGX Thor, off-\gls{gpu} memory and board rails draw substantial power, so modeling only the \gls{gpu} core rail can invert which implementation or clock is energy-optimal.

Iterative calibration is equally bottlenecked by verification runtime. Cycle-level simulation of a large neural network exceeds seven days~\cite{photon2023}, and AccelWattch excludes kernels requiring more than two days~\cite{kandiah2021accelwattch}; because subsystems are coupled, revising one mechanism can invalidate downstream parameters and trigger repeated full-suite re-simulation. Across \MetricRtxFourZeroRevisions{} RTX~4090 calibration revisions (\Cref{fig:motivation}(c)), selective microbenchmark replay completes in \SI{\MetricRtxFourZeroSliceMinutes}{\minute} versus \SI{\MetricRtxFourZeroFullHours}{\hour} extrapolated for \MetricRtxFourZeroRevisions{} full microbenchmark replays ($\MetricRtxFourZeroSpeedup\times$), and measured application-level regression replay on RTX~3090~Ti runs $\MetricRtxThreeZeroSpeedup\times$ faster (\Cref{sec:eval-ablation}).

These timing, power, and verification bottlenecks stem from calibrating and re-validating coupled simulator parameters against aggregate application totals rather than isolated subsystem controls. We present \SysName{}, a mechanism-level calibration framework that isolates timing mechanisms with paired microbenchmarks designed for independent excitation, models cross-platform power in \PowerName{} from physically ordered per-event energies, and re-simulates only the workloads affected by each revision. Our main contributions are as follows:
\begin{itemize}
  \item \textbf{Ranking-Inversion Analysis and Isolated Calibration (\Cref{sec:theory}).} We derive when residuals invert 1-D timing and 2-D energy--latency rankings, show how independent excitation exposes cancellation to first order, and use paired controls to expose canceled errors without application fitting.
  \item \textbf{Cross-Platform Event-Energy Power Modeling (\Cref{sec:power}).} \PowerName{} fits per-event energies via order-constrained ridge regression over unit-consistent chains, decomposes power error across weights, counts, and duration, and verifies 2-D frontiers under each platform's supply-rail scope.
  \item \textbf{Dependency-Aware Selective Replay (\Cref{sec:dependency}).} A recalibration dependency graph and static \gls{sass} opcode filter restrict each revision to affected workloads, while opt-in flags isolate new extensions so checked compatibility launches on earlier \glspl{gpu} reproduce identical cycle and instruction counts.
  \item \textbf{Five-Platform Evaluation (\Cref{sec:methodology,sec:evaluation}).} Across A100, RTX~3090~Ti, RTX~4090, RTX~5090, and AGX Thor without application fitting, \SysName{} keeps offset-corrected primary-suite per-kernel timing \gls{mape} below \SI{\MetricTimingCeiling}{\percent}, cuts pairwise inversions to \SI{\MetricInversionsRateVernier}{\percent} on the \MetricClassicApps-application RTX~3090~Ti subset (\SI{\MetricAHundredInversionsRateVernier}{\percent} on A100), keeps full-simulation power \gls{mape} within \SIrange{\MetricPowerLow}{\MetricPowerHigh}{\percent}, and recovers \SIrange{\MetricDseHvLow}{\MetricDseHvHigh}{\percent} of measured energy--latency \gls{hv} while quantifying single-rail vs.\ board-input scope shifts on AGX Thor.
\end{itemize}

%% file: sections/02-related-work.tex
\section{Background and Related Work}
\label{sec:related}

\begin{table*}[t]
  \centering
  \caption{Representative \acrshort{gpu} Timing and Power Modeling Frameworks.}
  \label{tab:related-taxonomy}
  \scriptsize
  \begin{tblr}{
    width = \textwidth,
    colspec = {X[1.05,l,m] X[0.85,l,m] X[0.95,l,m] X[1.05,l,m] X[1.25,l,m] X[1.0,l,m]},
    row{1} = {font=\bfseries},
    rowsep = 1.2pt,
    colsep = 4pt,
  }
    \toprule
    Framework & Input Level & Outputs & Configurable Mechanisms & Calibration / Training Data & Evaluated Platforms \\
    \midrule
    GPGPU-Sim / Accel-Sim~1.0 \& 2.0~\cite{gpgpusim2009,khairy2020accelsim,accelsim2} & \acrshort{ptx} / \acrshort{sass} trace & Cycle timing (pairs with AccelWattch) & Cycle-level (cache, scheduler, interconnect) & Hardware specs + microbenchmarks + application correlation & Discrete \& datacenter (V100--B200) \\
    ModernGPU (Huerta et al.)~\cite{moderngpu2025} & \acrshort{sass} trace & Cycle timing & Cycle-level (modern \acrshort{sm} front-end) & \acrshort{sass} microbenchmarks + sensitivity analysis & 7 discrete \acrshortpl{gpu} \\
    Accel-Sim-J~\cite{accelsimj2025} & \acrshort{sass} trace & Cycle timing & Cycle-level & Microbenchmarks + JEDEC timing specs & Unified-memory \acrshort{soc} (Orin) \\
    FlashGPU-sim / GPU-Tile-Sim~\cite{flashgpusim,gputilesim} & \acrshort{ptx} / Tile IR & Cycle / event timing & Tile / AI-kernel parameters & Microbenchmarks / operator profiling & Discrete \& datacenter AI kernels \\
    NeuSight / EnergAIzer~\cite{neusight,energaizer} & Operator graph / timeline & AI operator latency / energy & Fixed commercial \acrshortpl{gpu} & Measured operator profiles + hardware specs & Datacenter \acrshortpl{gpu} (incl.\ H100) \\
    AccelWattch~\cite{kandiah2021accelwattch} & Hardware counters / \acrshort{sass} & Architecture power (whole-board) & Cycle-level (via Accel-Sim) & 102 microbenchmarks (quadratic programming) + validation-set prior selection & 3 \acrshortpl{gpu} (Pascal, Volta, Turing) \\
    G-Power / PowerTrain~\cite{gpower,powertrain2024} & Performance counters / features & \acrshort{gpu} / module total power & Fixed hardware (target tuning) & Measured source application power / target operating points & Discrete / Jetson modules \\
    \midrule
    \textbf{\SysName{} (Ours)} & \acrshort{sass} trace + counter events & Cycle timing + event-based power & \MetricGraphTotal{} subsystems (\acrshort{sm}, cache, interconnect, memory; opt-in extensions) & Isolated timing \& power microbenchmarks + selective replay & Discrete + datacenter + unified-memory \acrshort{soc} (5 \acrshortpl{gpu}) \\
    \bottomrule
  \end{tblr}
\end{table*}

As summarized in \Cref{tab:related-taxonomy}, prior \gls{gpu} modeling frameworks differ in microarchitectural configurability, predicted outputs, and calibration data: existing tools either expose cycle-level parameters without isolated multi-platform calibration or fit fixed hardware, whereas \SysName{} unifies isolated calibration, ordered multi-rail power modeling, and selective replay.

\subsection{Cycle-Level GPU Timing Simulators}
\label{sec:related-timing}

Open-source cycle-level \gls{gpu} simulation began with the \gls{ptx}-driven GPGPU-Sim~\cite{gpgpusim2009}, and MGPUSim~\cite{mgpusim2019} later extended cycle-level simulation to AMD \glspl{gpu}. Accel-Sim~1.0~\cite{khairy2020accelsim} added a \gls{sass} trace front-end, targeted microbenchmark tuning, correlation infrastructure, and integration with architecture-level power modeling~\cite{kandiah2021accelwattch}. Accel-Sim~2.0~\cite{accelsim2} added asynchronous execution models for Hopper and Blackwell. ModernGPU~\cite{moderngpu2025} remodeled the subcore pipelines and control-bit scoreboards of modern \glspl{sm} from \gls{sass} microbenchmarks, and Accel-Sim-J~\cite{accelsimj2025} calibrated unified-memory timing against JEDEC specifications on Jetson Orin. These simulators expose low-level microarchitectural parameters for \gls{dse}. Upstream ModernGPU provides validated configurations for Turing (SM75), Ampere desktop (SM86), and one Blackwell desktop target (RTX~5070~Ti), omitting A100 (SM80), RTX~4090, RTX~5090, and AGX Thor. Even with targeted microbenchmarks, high-dimensional parameter spaces still allow opposing subsystem errors to cancel in aggregate metrics, and these frameworks lack an automated dependency graph or opcode filter to scope regression replay after a revision.

\subsection{AI-Oriented and Abstracted Performance/Energy Models}
\label{sec:related-ai}

A complementary class of models trades microarchitectural configurability for fast prediction of AI workloads. Early analytical and machine-learning models estimated throughput, memory-level parallelism, and deep neural network training time~\cite{hong2009,roofline2009,paleo2017,habitat2021}. More recently, operator predictors such as NeuSight~\cite{neusight} and EnergAIzer~\cite{energaizer} estimate deep-learning latency and energy on fixed commercial \glspl{gpu}, while domain-specific simulators such as FlashGPU-sim~\cite{flashgpusim} (\gls{ptx}-level AI kernels) and GPU-Tile-Sim~\cite{gputilesim} (events on a tile-level intermediate representation) target matrix and attention workloads. Because operator predictors fix the hardware and AI-specific simulators target regular kernels rather than arbitrary \gls{sass} workloads, neither replaces calibrated cycle-level simulation when caches, schedulers, interconnects, or other device parameters change.

\subsection{GPU Power Modeling Frameworks}
\label{sec:related-power}

\gls{gpu} power models are either architecture-level analytical models or data-driven regression models. GPUWattch~\cite{gpuwattch2013} adapted McPAT~\cite{mcpat2009} to GPGPU-Sim, and AccelWattch~\cite{kandiah2021accelwattch} integrates with Accel-Sim to fit 22 dynamic scaling factors from 102 microbenchmarks by quadratic programming, ordering some execution-unit energies and evaluating hardware-counter and simulated-counter inputs separately. However, AccelWattch omits memory-hierarchy ordering constraints (shared memory, L1, L2, and DRAM), selects Fermi GPUWattch (\SI{\MetricAccelWattchFermiPriorErr}{\percent} \gls{sass}-sim validation \gls{mape}) over all-ones initialization (\SI{\MetricAccelWattchOnesPriorErr}{\percent}), and validates only at fixed clocks against one whole-board sensor rather than multi-implementation, multi-frequency frontiers or unified-memory \glspl{soc}. Data-driven models adapt quickly to existing hardware: G-Power~\cite{gpower} builds an architecture-level foundation model from measured application power on a known source card and fine-tunes it with microbenchmarks on a target card, while PowerTrain~\cite{powertrain2024} adapts empirically across Jetson operating points. Neither, however, provides replaceable microarchitectural energy components for unfabricated designs.

%% file: sections/03-overview.tex
\section{\SysName{} Framework Overview}
\label{sec:overview}

\begin{figure*}[t]
  \centering
  \includegraphics[width=\textwidth]{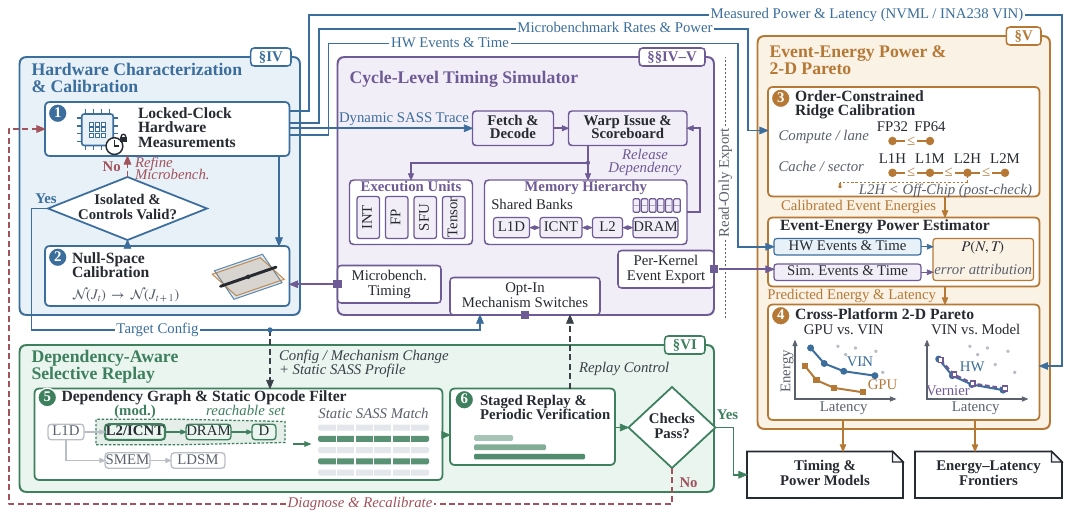}
  \caption{Data flow of \SysName{} around the cycle-level \acrshort{gpu} timing simulator (center): \textcircled{1}~locked-clock hardware measurements and \textcircled{2}~null-space calibration (\Cref{sec:theory}); \textcircled{3}~order-constrained ridge calibration (ordering L1/L2 hit and miss energies L1H$\le$L1M$\le$L2H$\le$L2M) and \textcircled{4}~cross-platform 2-D Pareto evaluation in \PowerName{} (\Cref{sec:power}); \textcircled{5}~dependency graph and static \acrshort{sass} opcode filter, and \textcircled{6}~staged replay with periodic verification (\Cref{sec:dependency}).}
  \label{fig:overview}
\end{figure*}

To address these limitations, \SysName{} organizes timing calibration, event-energy power modeling, and selective replay around a cycle-level timing simulator built atop ModernGPU~\cite{moderngpu2025} and Accel-Sim~\cite{khairy2020accelsim,accelsim2} (\Cref{fig:overview}), isolating architecture-specific extensions behind opt-in configuration flags. Two rules govern calibration: application runtimes and power never enter timing or energy parameter fitting (isolated microbenchmarks calibrate all fitted parameters, with five-\gls{gpu} evaluations taken from validated per-platform replays), and \PowerName{} reads timing-simulator exports without feeding back into timing calibration. Locked-clock microbenchmarks, \gls{sass} traces, and hardware specs configure the simulator (\textcircled{1}--\textcircled{2}), \PowerName{} computes 2-D frontiers from its exports (\textcircled{3}--\textcircled{4}), and selective replay governs iterative revisions (\textcircled{5}--\textcircled{6}).

\paragraph*{1) Microbenchmark-Driven Timing Calibration (\Cref{sec:theory}; \textcircled{1}--\textcircled{2})}
For each \gls{gpu}, \SysName{} locks clocks, captures \gls{sass} traces, runs timing and steady-state power microbenchmarks (\textcircled{1}), and replays timing microbenchmarks to isolate per-mechanism residuals (\textcircled{2}). Each latency, throughput, or discrete mechanism updates only when paired positive/negative controls isolate the target unit within silicon repeatability tolerance $\varepsilon$, after which verified microbenchmarks stay active as regression constraints. Two warm-up microbenchmark chain lengths determine the fixed launch offset $D$ outside the in-kernel timing window (\Cref{sec:theory-microbench}).

\paragraph*{2) Cross-Platform Event-Energy Power Modeling (\Cref{sec:power}; \textcircled{3}--\textcircled{4})}
\PowerName{} fits per-event energies solely from steady-state microbenchmarks via order-constrained ridge regression (\textcircled{3}) and accepts either \gls{ncu} counters or simulator exports to separate weight, count, and duration errors. Step~\textcircled{4} evaluates 2-D energy--latency frontiers across competing implementations and locked clocks under each platform's \emph{power-measurement scope} (the rails covered by its sensor): \emph{whole board} (\gls{nvml}) on discrete/datacenter cards and \emph{board input} (carrier-board INA238 power monitor, \texttt{VIN}) on AGX Thor, with the single \gls{gpu} rail as a comparison scope.

\paragraph*{3) Dependency-Aware Selective Replay (\Cref{sec:dependency}; \textcircled{5}--\textcircled{6})}
After any revision, \SysName{} queries the dependency graph for affected microbenchmarks and $D$, applies the static \gls{sass} opcode filter (\textcircled{5}), replays the selected subset from fast screening to full-scale suites, and periodically verifies the excluded complement to catch unmodeled coupling (\textcircled{6}). Opt-in toggles stay disabled on earlier \glspl{gpu} so checked compatibility launches reproduce pre-revision cycle and instruction counts identically.

%% file: sections/04-calibration-theory.tex
\section{Ranking-Inversion Analysis and Microbenchmark-Driven Calibration}
\label{sec:theory}

Calibrating against aggregate runtimes hides opposing subsystem errors that invert design rankings. Below we derive when residuals invert 1-D and 2-D order, formalize how independent excitation contracts the local null space, and show how \SysName{} builds isolated controls and removes fixed launch overhead on silicon.

\subsection{Why Aggregate Fitting Causes Ranking and Pareto Inversions}
\label{sec:theory-inversions}

\begin{figure*}[t]
  \centering
  \includegraphics[width=\textwidth]{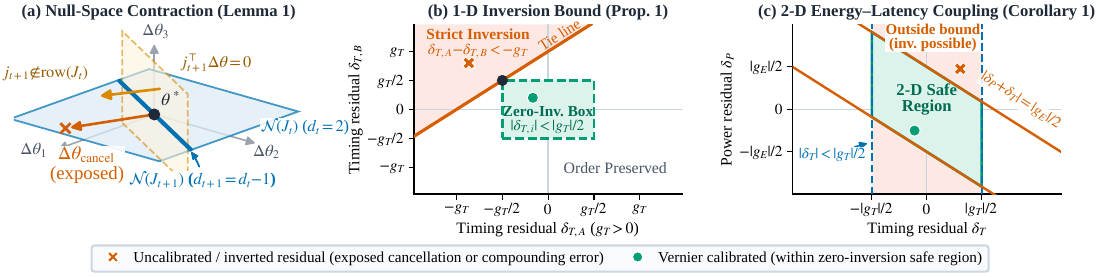}
  \caption{Geometric interpretation of \SysName{}'s calibration and ordering analysis.
  (a)~\textbf{Null-space contraction (\Cref{lem:nullspace}):} an independent microbenchmark ($j_{t+1} \notin \operatorname{row}(J_t)$) cuts $\NullSpace{J_t}$ along $j_{t+1}^\top\Delta\theta=0$, reducing $d_t$ by one and exposing the canceling perturbation $\Delta\theta_{\mathrm{cancel}}$.
  (b)~\textbf{1-D pairwise boundary (\Cref{prop:1d-inversion}):} for $g_T > 0$, inversion occurs above the equal-prediction line ($\delta_{T,A}-\delta_{T,B} < -g_T$), while the dashed box ($\max(|\delta_{T,A}|,|\delta_{T,B}|) < |g_T|/2$) preserves order.
  (c)~\textbf{2-D sufficient region (\Cref{cor:2d-pareto}):} intersecting $|\delta_T| < |g_T|/2$ and $|\delta_P+\delta_T| < |g_E|/2$ yields a sufficient parallelogram; outside it, same-sign $\delta_P$ enables energy-axis inversions even when timing stays within its band.}
  \label{fig:theory}
\end{figure*}

To quantify how small subsystem residuals must remain to preserve design rankings, we analyze ordering in log space, where runtime ratios and multiplicative errors become additive and the energy residual ($E = P \cdot T$) splits into power and timing terms. Consider two candidate designs $A$ and $B$ with measured runtimes $T_A, T_B > 0$ and simulated runtimes $\hat{T}_A, \hat{T}_B > 0$. In \gls{dse} the candidates are microarchitectural configurations; on silicon, we validate ordering with implementation--clock proxy spaces that pair competing software implementations with locked clocks (\Cref{sec:power-multirail}). With the true log gap $g_T = \ln(T_A / T_B)$ and the log timing residual $\delta_{T,i} = \ln(\hat{T}_i / T_i)$, the simulated gap satisfies
\begin{equation}
  \hat{g}_T = \ln\!\left(\frac{\hat{T}_A}{\hat{T}_B}\right) = g_T + (\delta_{T,A} - \delta_{T,B}).
  \label{eq:gap-identity}
\end{equation}

\begin{proposition}[1-D Pairwise Inversion and Sufficient Order Bounds]
\label{prop:1d-inversion}
For any distinguishable pair ($g_T \neq 0$), a strict ranking inversion ($\Sign(\hat{g}_T) = -\Sign(g_T)$) occurs if and only if
\begin{equation}
  \Sign(g_T)\,(\delta_{T,A} - \delta_{T,B}) < -|g_T|,
  \label{eq:inversion-iff}
\end{equation}
and equality yields equal predicted runtimes. Moreover, keeping both residuals within $\max(|\delta_{T,A}|, |\delta_{T,B}|) < |g_T|/2$ guarantees strict order preservation because it implies $|\delta_{T,A} - \delta_{T,B}| < |g_T|$.
\end{proposition}

\Cref{fig:theory}(b) illustrates \Cref{prop:1d-inversion} in the $(\delta_{T,A}, \delta_{T,B})$ residual plane for a pair with $g_T > 0$ ($T_A > T_B$). Residual pairs beyond the orange line ($\delta_{T,A} - \delta_{T,B} = -g_T$) reverse the ordering, whereas pairs inside the dashed green box preserve it. To see why aggregate error cancellation breaks down during \gls{dse}, under small perturbations, additive subsystem time shares, and shared per-subsystem relative errors $\eta_k$, approximate each residual across $K$ hardware subsystems as $\delta_{T,i} \approx \sum_{k=1}^{K} w_{i,k} \eta_k$ ($\sum_k w_{i,k}=1$). Opposing subsystem errors can cancel on design $A$ ($\sum_k w_{A,k} \eta_k \approx 0$), whereas changing the problem size, implementation, or microarchitectural configuration shifts the weights to $w_{B,k} \neq w_{A,k}$ and produces a signed residual difference $\delta_{T,A} - \delta_{T,B} \approx \sum_k (w_{A,k} - w_{B,k}) \eta_k$ that can cross the inversion boundary in \Cref{eq:inversion-iff}.

Because \gls{gpu} design selection also depends on energy, let $P_i, \hat{P}_i > 0$ denote the measured and simulated average power of design $i$, with measured energy $E_i = P_i T_i$, simulated energy $\hat{E}_i = \hat{P}_i \hat{T}_i$, log power residual $\delta_{P,i} = \ln(\hat{P}_i / P_i)$, and true energy gap $g_E = \ln(E_A / E_B)$. The log energy residual is the sum of the power and timing residuals:
\begin{equation}
  \delta_{E,i} = \ln\!\left(\frac{\hat{E}_i}{E_i}\right) = \delta_{P,i} + \delta_{T,i}.
  \label{eq:energy-decomp}
\end{equation}
Applying \Cref{prop:1d-inversion} to the latency axis and, through \Cref{eq:energy-decomp}, to the energy axis gives the following corollary.

\begin{corollary}[Sufficient Bounds for 2-D Energy--Latency Order]
\label{cor:2d-pareto}
For any pair $(A, B)$ with $g_T, g_E \neq 0$, if
\begin{align}
  \max(|\delta_{T,A}|, |\delta_{T,B}|) &< \frac{|g_T|}{2}, \notag \\
  \max(|\delta_{P,A}+\delta_{T,A}|, |\delta_{P,B}+\delta_{T,B}|) &< \frac{|g_E|}{2},
  \label{eq:2d-sufficient}
\end{align}
then the simulator preserves the pairwise order of $A$ and $B$ on both axes and hence their Pareto relation.
\end{corollary}

\Cref{fig:theory}(c) illustrates the per-design sufficient region of \Cref{eq:2d-sufficient} on the $(\delta_T, \delta_P)$ plane (dropping the candidate index $i$). Outside the green parallelogram (orange cross), a same-sign $\delta_P$ compounds with $\delta_T$ and can invert the energy order even when timing stays within its bound, which motivates independent power calibration (\Cref{sec:power}).

\subsection{Calibration Rules and Local Null-Space Contraction}
\label{sec:theory-nullspace}

Preventing the weight-shift inversions of \Cref{sec:theory-inversions} requires bounding individual subsystem errors $\eta_k$ rather than matching aggregate totals. To formalize parameter identifiability, we partition the parameter vector $\theta = (\theta_{\mathrm{spec}}, \theta_{\mathrm{cal}}, \theta_{\mathrm{inh}})$ into fixed hardware specifications and locked clocks ($\theta_{\mathrm{spec}}$), microbenchmark-calibrated parameters ($\theta_{\mathrm{cal}}$), and inherited defaults not yet verified on the target device ($\theta_{\mathrm{inh}}$). Only $\theta_{\mathrm{free}} = (\theta_{\mathrm{cal}}, \theta_{\mathrm{inh}}) \in \Real^{p_f}$ is adjustable, and because $p_f$ greatly exceeds the number of aggregate application metrics, fitting to applications is underdetermined. \SysName{} therefore follows two rules. (i)~\emph{Isolated parameter updates:} a parameter or architectural mechanism is updated only when an isolated microbenchmark excites the target unit and distinguishes it from competing hypotheses, and never to fit applications. (ii)~\emph{Diagnostic retention:} when a microbenchmark-verified refinement raises aggregate application error, \SysName{} retains it to diagnose previously masked errors and rechecks the controls instead of reverting it.

A local first-order model explains cancellation and guides microbenchmark design. Let $y_\ell(\theta)$ be the scalar timing response of the $\ell$-th calibrated microbenchmark. Around $\theta^*$, the first-order sensitivities of $t$ microbenchmarks form the local Jacobian $J_t \in \Real^{t \times p_f}$ with rows $j_\ell^\top = \nabla_{\theta_{\mathrm{free}}} y_\ell(\theta^*)^\top$. Any perturbation in the null space $\NullSpace{J_t} = \{\Delta\theta \in \Real^{p_f} : J_t \Delta\theta = 0\}$ (dimension $d_t = \dim \NullSpace{J_t}$) is unobservable to first order. For an aggregate metric $\Phi(\theta)$, any nonzero $\Delta\theta_{\mathrm{cancel}} \in \NullSpace{J_t}$ satisfying $\nabla_{\theta_{\mathrm{free}}} \Phi(\theta^*)^\top \Delta\theta_{\mathrm{cancel}} = 0$ leaves all microbenchmarks and $\Phi$ unchanged to first order (\Cref{fig:theory}(a)); we call $\Delta\theta_{\mathrm{cancel}}$ a \emph{canceling perturbation}.

\begin{lemma}[Monotonic Null-Space Contraction]
\label{lem:nullspace}
Fix the linearization point $\theta^*$. If a new isolated microbenchmark has local sensitivity $j_{t+1} \notin \operatorname{row}(J_t)$, i.e., a nonzero projection onto $\NullSpace{J_t}$, then appending $j_{t+1}^\top$ to $J_t$ to form $J_{t+1}$ reduces the local null-space dimension by one:
\begin{equation}
  d_{t+1} = \dim \NullSpace{J_{t+1}} = d_t - 1.
  \label{eq:dof-shrink}
\end{equation}
\end{lemma}

The lemma follows from rank--nullity ($d_t = p_f - \operatorname{rank}(J_t)$). In \Cref{fig:theory}(a), intersecting the blue plane $\NullSpace{J_t}$ with the new hyperplane $j_{t+1}^\top \Delta\theta = 0$ (yellow) leaves the line $\NullSpace{J_{t+1}}$; an independent row does not expose every direction automatically, but any canceling perturbation satisfying the non-orthogonality condition $j_{t+1}^\top \Delta\theta_{\mathrm{cancel}} \neq 0$ becomes a measurable residual.

\begin{remark}[Discrete Choices and Constraint Re-Validation]
\label{rem:discrete-anchors}
Discrete choices, such as cache hashing or arbitration policies, are not differentiable and do not appear in $J_t$; \SysName{} evaluates each finite candidate set and discards candidates whose microbenchmark responses deviate from silicon beyond $\varepsilon$, the tolerance set by the spread of repeated silicon measurements for each microbenchmark. \Cref{lem:nullspace} also assumes that earlier constraints still hold. Whenever an upstream refinement changes the response of a microbenchmark already in $J_t$, that constraint must be re-validated within $\varepsilon$ before the rank increase counts, and the dependency graph of \Cref{sec:dependency} tracks these re-validations.
\end{remark}

\subsection{Constructing Linearly Independent Microbenchmarks on Silicon}
\label{sec:theory-microbench}

Guided by \Cref{lem:nullspace}, we design for independent excitation by addressing two failure modes: \emph{insufficient excitation} ($j_{t+1} \approx 0$) and \emph{aliasing}, where competing mechanisms yield identical cycle counts. Across the \MetricGraphTotal{} subsystems of \Cref{sec:dependency}, \SysName{} uses three practical isolation heuristics (rather than a formal proof of numerical rank above noise): (i)~pointer-chasing or dependency chains prevent \texttt{ptxas} hoisting; (ii)~paired positive and negative controls with identical instruction footprints isolate exact cycle deltas; and (iii)~\gls{ncu} counters reject timing matches with wrong event counts.

Nsight Systems timelines include fixed near-microsecond launch and teardown overhead outside simulated execution. \SysName{} runs two warm-up microbenchmark chain lengths, subtracts each kernel's in-kernel timing window from hardware and simulated durations, and averages the two outside-window residuals equally to obtain the \emph{fixed launch offset} $D$. For $T_{\mathrm{hw}} > D$, offset-corrected ($-D$) relative error is $[T_{\mathrm{sim}}-(T_{\mathrm{hw}}-D)]/(T_{\mathrm{hw}}-D)$; we also report raw error ($D{=}0$). Because $D$ depends on simulator build and configuration (e.g., retiring timestamp stores into post-execution drain shifts outside-window cycles), $D$ is a terminal node of $\DepGraph$ (\Cref{sec:dependency}).

Two hardware cases illustrate how isolated microbenchmarks expose cancellation and resolve aliasing:
\begin{itemize}
  \item \textbf{AGX Thor memory hierarchy:} A cold-cache pointer-chase microbenchmark initially showed only about \SI{\MetricThorCancellationApprox}{\percent} total timing error, yet working-set sweeps isolating \gls{l1d}, L2, and LPDDR5X revealed a $\MetricThorOnChipBias$-cycle on-chip overestimate that canceled a $\MetricThorOffChipBias$-cycle off-chip bias.
  \item \textbf{RTX~3090~Ti constant-cache sharing:} In \gls{ncu} terminology, each \gls{sm} within a \gls{gpc} has an \gls{imc} for immediate constant-bank operands and an \gls{idc} for explicit \texttt{LDC} loads, both backed by a cluster-shared \gls{gcc} and by L2. Because single-\gls{sm} \texttt{LDC} tests cannot distinguish a private cache, a \gls{gpc}-shared cache, and L2, we built a cross-\gls{sm} reload test in which a producer \gls{sm} warms a line via an \gls{imc} access (leaving the consumer's private \gls{idc} cold) and a consumer \gls{sm} reloads it through \MetricGccChainShort/\MetricGccChainMiddle/\MetricGccChainLong-step \texttt{LDC} chains. Subtracting the consumer's second-pass \gls{idc}-hit latency from its first-pass latency gave identical deltas for same-\gls{sm} and intra-\gls{gpc} reloads (\MetricGccLocalShort/\MetricGccLocalMiddle/\MetricGccLocalLong{} cycles, hitting the shared \gls{gcc} with no added L2 sectors). Inter-\gls{gpc} reloads, by contrast, missed the \gls{gcc} and rose to \MetricGccRemoteShort/\MetricGccRemoteMiddle/\MetricGccRemoteLong{} cycles (+\MetricGccAddedSectors{} L2 sectors on the 4-step chain, $4\times8$ sectors), which identified the shared \gls{gcc} without application data.
\end{itemize}

%% file: sections/05-power-pareto.tex
\section{Cross-Platform Event-Energy Power Modeling and Pareto Verification}
\label{sec:power}

Because \Cref{eq:energy-decomp} couples residuals via $\delta_E = \delta_P + \delta_T$, 2-D selection requires bounding $\delta_P$ across platforms without application fitting. \PowerName{} isolates dynamic load under each platform's supply-rail scope, fits ordered event energies, decomposes error across weights, counts, and duration, and verifies 2-D frontiers on silicon proxy spaces.

\subsection{Steady-State Power Measurement}
\label{sec:power-measurement}

Because board sensors integrate over milliseconds, \PowerName{} locks clocks on every \gls{gpu}, reaches thermal steady state, and loops each microbenchmark unprofiled for several seconds to sample power; \gls{ncu} counters run separately so replay never perturbs power. Cross-frequency idle sweeps separate fixed peripherals $P_{\mathrm{fixed}}$ (fans, board circuitry) from clock- and temperature-dependent idle power $P_{\mathrm{idle}}$ (exponential die leakage, clock tree, memory background) and load-dependent regulator losses, isolating net dynamic chip-and-memory load $\Delta P_{\mathrm{dyn}}$.

Whole-board \gls{nvml} readings cover discrete and datacenter cards, whereas AGX Thor splits compute, shared LPDDR5X (\gls{emc}), and system fabric across rails. \PowerName{} fits event-energy models for the three on-module supplies (\texttt{VDD\_GPU}, \texttt{VDD\_CPU\_SOC\_MSS}, and \texttt{VIN\_SYS\_5V0}) and adds the measured idle residual and incremental regulator loss to predict carrier-board \texttt{INA238 VIN} input power. Sensing only \texttt{VDD\_GPU} defines the \emph{\gls{gpu}-rail} scope, which omits shared memory and regulator losses and can alter frontier membership (\Cref{sec:eval-pareto}).

\subsection{Solver Trade-Offs and Order-Constrained Ridge Regression}
\label{sec:power-calibration}

Counter collinearity makes unconstrained power fitting unstable. Given a microbenchmark event-rate matrix $X \in \Real^{m \times q}$ and net dynamic load $\Delta P_{\mathrm{dyn}} \in \Real^{m}$, solving for the per-event energies $e \in \Real^{q}$ with \gls{ols} admits negative coefficients, while \gls{nnls} enforces nonnegativity yet still allows L1-hit energy to exceed L2-miss energy. Prior quadratic programming~\cite{kandiah2021accelwattch} orders only selected execution units and selects between all-ones and Fermi priors via validation-set application error. \PowerName{} instead solves unit-consistent, order-constrained ridge regression solely on microbenchmarks:
\begin{equation}
\begin{aligned}
  \min_{e \in \Real^{q}} \quad & \| X e - \Delta P_{\mathrm{dyn}} \|_2^2 + \lambda \| W(e - e_0) \|_2^2 \\
  \text{subject to} \quad & e_{\min} \le e \le e_{\max}, \quad C_{\mathrm{ord}}\, e \le 0,
\end{aligned}
\label{eq:ordered-ridge}
\end{equation}
where $\lambda > 0$ and $W = \operatorname{diag}(e_0)^{-1}$ regularize correlated event families toward positive architecture-level physical prior energies $e_0$ (never fitted to applications), $[e_{\min}, e_{\max}]$ bounds each coefficient, and $C_{\mathrm{ord}}\, e \le 0$ encodes monotonic energy inequalities. For RTX~3090~Ti and A100, $X$ has 22 and 24 steady-state microbenchmark rows, respectively, and 18 architectural event columns. Architecture-specific energy templates supply $e_0$. We solve \Cref{eq:ordered-ridge} via sequential least-squares programming (SLSQP) at $\lambda=\MetricRidgeLambda$, so a \MetricRidgeDeviation\% deviation in one coefficient costs as much as a single \SI{\MetricRidgeResidual}{\watt} residual.

Because events carry distinct units (compute lanes, shared-memory bank words, 32-byte cache sectors) and count non-overlapping per-level activities, $C_{\mathrm{ord}}$ enforces five unit-consistent ordering inequalities during optimization: $\mathrm{FP32} \le \mathrm{FP64}$, $\mathrm{L1D\ read\ hit} \le \mathrm{L1D\ read\ miss} \le \mathrm{L2\ read\ hit} \le \mathrm{L2\ read\ miss}$, and $\mathrm{L1D\ write\ hit} \le \mathrm{L2\ write\ hit}$. Because DRAM columns are parameterized per command, an extended post-fit physical check (eight checks on RTX~3090~Ti, seven on A100) further verifies write-hierarchy order and sector-converted off-chip bounds ($\mathrm{L2\ read\ hit} < \mathrm{off\text{-}chip\ read}$). Shared-memory accesses and DRAM commands appear explicitly in $X$, singular values and variance inflation factors track collinearity, and weakly excited events shrink toward $e_0$ via ridge regularization.

\subsection{Counter Interface and Power Error Decomposition}
\label{sec:power-attribution}

A power prediction error can stem from energy weights and baselines, from miscounted events, or from the simulated duration $T$, because average dynamic power scales as $1/T$. \PowerName{} runs offline on per-kernel records that the timing simulator exports at kernel entry and exit: counts of instruction fetch and issue, active execution lanes, register reads, shared-memory bank words, L1/L2 sectors, interconnect flits, and DRAM commands, together with the kernel duration. Hardware counters collected with \gls{ncu} map onto the same event representation (using observable sector or instruction-throughput proxies where a commercial device lacks a direct internal counter).

For fixed $e$ and clocks, net dynamic chip-and-memory load is $L_{\mathrm{dyn}}(N, T) = e^\top N / T$ (scaled by active duty cycle on Thor; discrete loops stay near unity). Adding clock- and temperature-conditioned idle power gives regulated load $L(N, T) = L_{\mathrm{dyn}}(N, T) + P_{\mathrm{idle}}$, and board power applies load-dependent regulator efficiency $\eta(L)$ plus fixed peripherals: $P(N, T) = L(N, T)/\eta(L(N, T)) + P_{\mathrm{fixed}}$ (with paired idle correction where calibrated, and per-rail conversion terms on Thor). Let $(N_h, T_h)$ denote \gls{ncu} counts and measured duration, $(N_s, T_s)$ simulated counts and duration, and $P_h$ measured power. For any unified estimator $P(N, T)$, comparing \emph{HW-counter} $P(N_h, T_h)$ and \emph{full-simulation} $P(N_s, T_s)$ against $P_h$ yields the exact telescoping identity:
\begin{align}
  P(N_s, T_s) - P_h
  &= \underbrace{\bigl[P(N_h, T_h) - P_h\bigr]}_{\text{Energy weights \& baseline}} \notag \\
  &\quad + \underbrace{\bigl[P(N_s, T_h) - P(N_h, T_h)\bigr]}_{\text{Event-count error}} \notag \\
  &\quad + \underbrace{\bigl[P(N_s, T_s) - P(N_s, T_h)\bigr]}_{\text{Duration error}},
  \label{eq:power-decomp}
\end{align}
where $P(N_s, T_h)$ swaps in simulated counts at measured duration; both estimates condition $P_{\mathrm{idle}}$ on the same measured die temperature (and Thor active duty cycle) to isolate model error from thermal drift. Although \Cref{eq:power-decomp} is exact pointwise with signs, aggregate \gls{mape} differences across estimators are not signed additive components. Our 2$\times$2 attribution (\Cref{sec:eval-power}) also checks $P(N_h, T_s)$ to isolate duration error at fixed hardware counts, separating weight revisions from timing or counting fixes.

\subsection{Cross-Platform Pareto Protocol and Unified-Memory Adaptation}
\label{sec:power-multirail}

Because silicon ground truth exists only for fabricated \glspl{gpu}, microarchitectural parameter sweeps cannot be measured on hardware. We therefore test 2-D Pareto fidelity on \emph{implementation--clock proxy spaces}, which pair competing CUDA implementations of the same task with locked \gls{gpu} clocks (and \gls{emc} clocks on AGX Thor). On silicon, each operating point measures steady-state back-to-back burst periods, whereas full simulation evaluates the second (warm-L2) launch at requested clocks; each configuration $i$ maps to power--latency $(P_i, T_i)$ and energy--latency $(E_i{=}P_i T_i, T_i)$ coordinates. On AGX Thor, summing sub-rail predictions omits board-level regulator loss and idle overhead, so \PowerName{} uses matched idle sweeps and compute/memory microbenchmarks across \gls{gpu}$\times$\gls{emc} clock pairs to fit the three sub-rail models together with the idle residual and incremental conversion loss, predicting the carrier-board input power alongside the individual rails.

To separate power-measurement scope effects from simulator error on AGX Thor, we apply a two-stage protocol. Stage~(i) compares measured \texttt{VDD\_GPU} against \texttt{INA238 VIN} frontiers directly on silicon to quantify frontier overlap and excess board-input energy. Stage~(ii) fixes the scope to \texttt{INA238 VIN} (or \gls{nvml} on discrete cards) and compares both the HW-counter $(N_h, T_h)$ and full-simulation $(N_s, T_s)$ frontiers against silicon (\Cref{sec:method-fairness}).

%% file: sections/06-dependency-slicing.tex
\section{Calibration Dependency Graph and Selective Replay}
\label{sec:dependency}

\begin{figure*}[t]
  \centering
  \includegraphics[width=\textwidth]{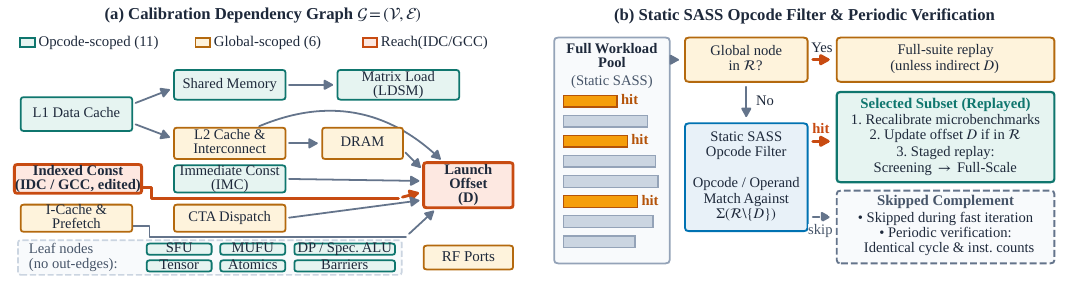}
  \caption{Dependency-aware selective replay in \SysName{}.
  (a)~\textbf{Calibration dependency graph $\DepGraph$:} \MetricGraphTotal{} microarchitectural subsystems partitioned into \MetricGraphOpcode{} opcode-scoped nodes (teal) and \MetricGraphGlobal{} global-scoped nodes (amber). Edges mark the downstream microbenchmarks and launch offset $D$ to recheck after a revision. Highlighted: an opcode-scoped \acrshort{idc}/\acrshort{gcc} update reaches only $D$ and stays local, whereas an \acrshort{l1d} update reaches global memory nodes and triggers full-suite replay.
  (b)~\textbf{Static \acrshort{sass} opcode filter:} for opcode-scoped revisions, matching disassembled kernel opcodes against the reachable subsystems selects the affected workloads, and the excluded kernels are rechecked periodically.}
  \label{fig:dependency}
\end{figure*}

Maintaining microbenchmark-driven calibration across \gls{gpu} generations raises three challenges for every simulator \emph{revision}, i.e., a model or parameter update evaluated across the benchmark suite. First, as \Cref{rem:discrete-anchors} notes, modifying an upstream mechanism can invalidate downstream constraints in $J_t$ and shift $D$, which breaks the premise of \Cref{lem:nullspace}. Second, a mechanism added for a newer generation must not alter calibrated behavior on earlier \glspl{gpu}. Third, replaying full suites across repeated revisions accumulates tens of hours per \gls{gpu} (\Cref{fig:motivation}(c)). \SysName{} resolves these issues by combining a subsystem dependency graph with default-off architecture extensions and a static \gls{sass} opcode filter.

\subsection{Calibration Dependency Graph and Cross-Generation Isolation}
\label{sec:dependency-graph}

To track invalidated calibration constraints without breaking earlier targets, we represent simulator recalibration dependencies as a directed acyclic graph $\DepGraph$ (\Cref{fig:dependency}(a)). Each vertex $v \in \mathcal{V}$ corresponds to one of \MetricGraphTotal{} subsystems (such as \gls{sfu}, \gls{idc}/\gls{gcc}, shared memory, \gls{l1d}, L2/interconnect, DRAM, and the launch-offset node $D$) and records its simulator parameters, model modules, calibration microbenchmarks, and triggering opcode patterns. A directed edge $(u, v) \in \mathcal{E}$ means that modifying subsystem $u$ can alter the simulated timing of subsystem $v$, so the microbenchmarks of $v$ must be rechecked. Because modern \glspl{sm} share a unified on-chip SRAM and port structure between \gls{l1d} and shared memory, \gls{l1d} reaches matrix loads (\texttt{LDSM}) through shared memory and reaches $D$ through L2/interconnect and DRAM. In contrast, \gls{idc}/\gls{gcc}, the \gls{sfu}, arithmetic pipelines, local atomic timing, and barriers have no path to any other global node and reach at most $D$.

The \MetricGraphOpcode{} opcode-scoped nodes select kernels by instruction and operand class; representative triggering opcodes include \gls{idc}/\gls{gcc} (\texttt{LDC}); \gls{imc} (\texttt{ULDC}, constant banks); matrix loads (\texttt{LDSM}); tensor (\texttt{HMMA}); \gls{sfu} queue (conversions, \texttt{MUFU}); transcendental latency (\texttt{MUFU}); \gls{l1d} (\texttt{LDG}/\allowbreak\texttt{STG}/\allowbreak\texttt{LDL}/\allowbreak\texttt{STL} and global \texttt{ATOM}/\allowbreak\texttt{RED}, routing global atomics to L2); shared memory (\texttt{LDS}/\allowbreak\texttt{STS}/\allowbreak\texttt{ATOMS}/\allowbreak\texttt{LDGSTS}); double-precision/special arithmetic (\texttt{DFMA}/\allowbreak\texttt{DADD}/\allowbreak\texttt{DMUL}); atomic latency (\texttt{ATOM}/\allowbreak\texttt{RED}); and barriers (\texttt{BAR}/\allowbreak\texttt{MEMBAR}). The \MetricGraphGlobal{} global nodes are $D$, instruction cache/prefetch, L2/interconnect, DRAM, register-file ports, and \gls{cta} dispatch (\Cref{sec:dependency-slicing}).

\begin{algorithm}[t]
\caption{Dependency-Aware Calibration and Selective Replay}
\label{alg:incremental}
\footnotesize
\DontPrintSemicolon
\KwIn{Dependency graph $\DepGraph$, candidate revision $\Delta\mathcal{M}$, benchmark suite $\mathcal{W}$, static \acrshort{sass} instruction profile $\mathcal{S}$, target config $\theta$.}
\KwOut{Updated configuration $\theta'$ or failing microbenchmark residuals.}
Map modified simulator modules or parameters in $\Delta\mathcal{M}$ to seed vertices $\mathcal{V}_0 \subseteq \mathcal{V}$\;
Compute reachable set $\mathcal{R} \gets \mathrm{Reach}(\mathcal{G}, \mathcal{V}_0)$\;
Run the compatibility regression set on earlier targets with new opt-in mechanisms of $\Delta\mathcal{M}$ disabled\;
\If{any checked launch on an earlier target changes its cycle or instruction count}{
  \Return{\textbf{reject} $\Delta\mathcal{M}$ (breaks cross-generation compatibility)}\;
}
Collect affected microbenchmarks $\mathcal{P}_{\mathcal{R}} \gets \bigcup_{v \in \mathcal{R}} \mathrm{Benchmarks}(v)$\;
Select workload subset $\mathcal{W}_{\mathrm{act}} \gets \mathrm{StaticOpcodeFilter}(\mathcal{W}, \mathcal{S}, \mathcal{V}_0, \mathcal{R})$\;
Recalibrate parameters in $\mathcal{R}$ using $\mathcal{P}_{\mathcal{R}}$ and paired controls\;
\If{$D \in \mathcal{R}$}{
  Recompute $D$ from the two warm-up microbenchmark chain lengths (\Cref{sec:theory-microbench})\;
}
Replay $\mathcal{W}_{\mathrm{act}}$ from screening to full-scale suites and log its errors for diagnosis\;
\If{periodic verification interval reached}{
  Check excluded complement $\mathcal{W} \setminus \mathcal{W}_{\mathrm{act}}$ with $\Delta\mathcal{M}$ enabled against pre-revision counts\;
}
\If{all microbenchmarks in $\mathcal{P}_{\mathcal{R}}$ match within their repeatability tolerances $\varepsilon$ and no checked excluded kernel changed counts}{
  Record parameter origins and return updated $\theta'$\;
}
\Return{failing residuals for targeted diagnosis (\Cref{sec:theory})}\;
\end{algorithm}

Every added mechanism (e.g., \gls{gpc}-shared constant caching, wide shared broadcasts, irreducible-polynomial (IPOLY) L2 hashing, or unified-memory contention) is disabled by default and enabled only where microbenchmarks validate it. \Cref{alg:incremental} checks backward compatibility (Lines~3--5), recalibrates $\mathcal{P}_{\mathcal{R}}$ and $D$ (Lines~6--10), and replays $\mathcal{W}_{\mathrm{act}}$ (Line~11); per diagnostic retention (\Cref{sec:theory-nullspace}), timing-calibration acceptance depends solely on $\mathcal{P}_{\mathcal{R}}$ and unchanged excluded-kernel counts, never on $\mathcal{W}_{\mathrm{act}}$ error.

\subsection{Static SASS Opcode Filter and Periodic Verification}
\label{sec:dependency-slicing}

Replaying the entire suite for an opcode-scoped revision, such as a change to \gls{sfu} queueing, wastes hours on kernels without matching instructions. \SysName{} therefore applies a static \gls{sass} opcode filter before simulation (\Cref{fig:dependency}(b)). For each benchmark kernel, a pre-extracted disassembly profile $\mathcal{S}$ lists the \gls{sass} opcodes and operand classes present in the timed kernel, $\Sigma(v)$ denotes the triggering opcode set of subsystem $v$, and $\Sigma(\mathcal{U}) = \bigcup_{v \in \mathcal{U}} \Sigma(v)$ lifts this set to a vertex subset $\mathcal{U}$.

\paragraph*{Local Selection vs.\ Full-Suite Replay}
When every non-$D$ vertex in $\mathcal{R}$ is opcode-scoped and $D \notin \mathcal{V}_0$, a benchmark $w \in \mathcal{W}$ enters $\mathcal{W}_{\mathrm{act}}$ if any of its kernels contains opcodes or operand classes in $\Sigma(\mathcal{R} \setminus \{D\})$ or has not yet been profiled in $\mathcal{S}$. Thus, modifying the \gls{idc}/\gls{gcc} or the \gls{sfu} stays local, whereas modifying the \gls{l1d} reaches global nodes (L2/interconnect and DRAM) and triggers full-suite replay. When an opcode-scoped revision reaches $D$ only indirectly, \SysName{} keeps local selection, updates $D$, and rescores cached cycle outputs under the new offset without re-simulating unchanged kernels; directly modifying launch-boundary modeling ($D \in \mathcal{V}_0$) triggers full-suite replay.

\paragraph*{Staged Replay and Periodic Verification}
Within $\mathcal{W}_{\mathrm{act}}$, benchmarks run from the fast screening suite to the full-scale suites so large discrepancies surface within seconds. Because static filtering cannot rule out unmodeled interactions between simulator modules, \SysName{} periodically replays the excluded complement $\mathcal{W} \setminus \mathcal{W}_{\mathrm{act}}$ with the new mechanism enabled and compares it against the pre-revision simulator with the mechanism disabled. Any discrepancy exposes a missing edge in $\mathcal{G}$ or an incomplete pattern in $\Sigma(v)$.

%% file: sections/07-methodology.tex
\section{Experimental Methodology}
\label{sec:methodology}

\subsection{Hardware Platforms and Measurement Procedure}
\label{sec:method-platforms}

\input{tables/tab_platforms}

\Cref{tab:platforms} lists the five platforms, timing clocks, and fixed launch offsets $D$ (\Cref{sec:theory-microbench}). Timing errors use $-D$ (for $T_{\mathrm{hw}} > D$) unless marked raw ($D{=}0$). For power sweeps we use the requested core clocks $f$ (MHz) below and the memory clocks in \Cref{tab:platforms} except on Thor. At $f$ and $f_{\rm ref}$ we measure the net dynamic power difference $\Delta P$ between compute and idle-spin microbenchmarks. We scale core dynamic event energies by $r^2$, where
$r=V(f)/V(f_{\rm ref})=\sqrt{(\Delta P/f)/(\Delta P_{\rm ref}/f_{\rm ref})}$.
\par\smallskip
{\centering\scriptsize
\begin{tabular}{@{}lll@{}}
\toprule
GPU & Core MHz & Relative voltage $r$ in clock order\\
\midrule
A100 & 900, 1200, 1305 & 0.8834, 1.0000, 1.0975\\
3090 Ti & 600, 900, 1200 & 0.9861, 0.9773, 1.0074\\
 & 1500, 1800 & 1.0000, 1.0352\\
4090 & 900, 1200, 1500 & 0.9681, 0.9900, 1.0000\\
5090 & 900, 1200, 1492 & 0.9227, 0.9610, 1.0000\\
Thor & 630, 810, 990 & 0.8979, 0.9273, 0.9330\\
 & 1206, 1386, 1575 & 1.0000, 1.0118, 1.0436\\
\bottomrule
\end{tabular}\par}\smallskip
Thor pairs all six clocks with 665.6, 2750, and 4266\,MHz \gls{emc} for four fixed kernels in three tasks ($4\times6\times3=72$). Its multi-implementation sweep pairs 630, 990, 1206, and 1575\,MHz with the two extreme \gls{emc} clocks.

For single-clock timing, we collect \gls{sass} traces with \gls{nvbit}, kernel durations with Nsight Systems or device timers, and hardware counters with \gls{ncu}. In HW-counter power evaluations, non-reference clocks reuse locked reference-clock \gls{ncu} counts (\MetricAOneHundredNcuReuse/\MetricAHundredParetoPoints{} A100, \MetricRtxThreeZeroNcuReuse/\MetricRtxThreeZeroPowerPoints{} RTX~3090~Ti, \MetricRtxFourZeroNcuReuse/\MetricRtxFourZeroPowerPoints{} RTX~4090, \MetricBlackwellNcuReuse/\MetricBlackwellPowerPoints{} RTX~5090 at \MetricBlackwellNcuCore/\MetricBlackwellNcuMemory\,MHz, and \MetricThorNcuReferencePoints/\MetricThorPowerPoints{} Thor) as a fixed-count approximation evaluated with each point's measured burst period; A100 and RTX~5090 primary results reuse fixed prior-card voltage ratios. On RTX~5090, \MetricBlackwellStencilClockRelaxed/\MetricBlackwellStencilTotal{} short stencil points fell \SIrange{\MetricBlackwellStencilFreqDropLow}{\MetricBlackwellStencilFreqDropHigh}{\percent} below requested clocks (steady within window, missing $\pm\SI{\MetricBlackwellStencilFreqTol}{\mega\hertz}$) and were retained at $\ge\SI{\MetricBlackwellStencilClockMin}{\percent}$ steady clock. \gls{nvml} measures whole-board power on discrete/datacenter cards; Thor exposes three INA3221 module rails (\texttt{VDD\_GPU}, \texttt{VDD\_CPU\_SOC\_MSS}, \texttt{VIN\_SYS\_5V0}) and carrier-board \texttt{INA238 VIN}.

\subsection{Calibration Microbenchmarks and Evaluation Workloads}
\label{sec:method-workloads}

\input{tables/tab_workloads}

Each \gls{gpu} uses \MetricMicrobenchCountLow--\MetricMicrobenchCountHigh{} isolated microbenchmarks with positive and negative controls to set its calibrated parameters, and any parameter that no microbenchmark verifies keeps the inherited label of \Cref{sec:theory-nullspace}. Application errors enter neither parameter fitting nor solver initialization; on A100, choosing between two microbenchmark-fitted power parameterizations consulted measured-counter application error without refitting parameters.

The evaluation suites (\Cref{tab:workloads}) draw from Rodinia~\cite{che2009rodinia}, PolyBench/GPU~\cite{grauer2012polybench}, Parboil~\cite{stratton2012parboil}, Pannotia~\cite{che2013pannotia}, CUTLASS~\cite{thakkar2023cutlass}, ISPASS-2009~\cite{gpgpusim2009}, and DeepBench~\cite{deepbench2016}. Five-\gls{gpu} results come from validated per-platform replays. An 18-application \emph{screening suite} drives the first stage of \Cref{alg:incremental}, while the \emph{Primary Timing Suite} covers \MetricPrimaryApps{} apps on A100 and RTX~5090 (RTX~3090~Ti omits one unverified DeepBench case: 24/\MetricPrimaryLaunches; RTX~4090 has 25/\MetricRtxFourZeroPrimaryLaunches; AGX Thor excludes two DeepBench FP16 \gls{gemm} binaries requiring Blackwell \gls{clc}: 23/532). On RTX~3090~Ti, the \emph{Baseline-Common Subset} retains the \MetricClassicApps{} public Primary apps (including DeepBench FP16 \gls{gemm}) and omits four in-house kernels (FP32 vector, SpMV, and global/shared stencils).

For power and 2-D Pareto evaluation (\Cref{tab:workloads}), proxy spaces combine competing \gls{gemm} and stencil implementations across locked clocks. Unified-memory contention on AGX Thor is also evaluated with single-\gls{cta} pointer-chase, \MetricThorBwWriteCores-core CPU read/write and dirty-line, and \MetricThorBwHoldoutMib\,MiB streaming-read microbenchmarks.

\subsection{Baselines, Configurations, and Evaluation Metrics}
\label{sec:method-fairness}

We compare against \textbf{Accel-Sim~1.0} (AS1)~\cite{khairy2020accelsim}, \textbf{Accel-Sim~2.0} (AS2)~\cite{accelsim2}, and \textbf{ModernGPU} (ModGPU)~\cite{moderngpu2025} on identical \gls{sass} traces under \emph{Default} (upstream), \emph{Clock-Matched} (target clocks/specs), and \emph{Tuned} (microbenchmark parameters without \SysName{}'s added mechanisms) tiers across matched raw and offset-corrected intervals. Power references include the \emph{AccelWattch transfer test} (pre-warmed L2 across four clocks using unchanged AccelWattch XML~\cite{kandiah2021accelwattch}), the \MetricLiteratureKernelsLow--\MetricLiteratureKernelsHigh{} published \emph{AccelWattch/G-Power kernels} (scoring completing subsets per card), and \textbf{G-Power}~\cite{gpower} on separate kernels. \SysName{} builds on ModernGPU's subcore front-end, scoreboard, L0 caches, register file, and tensor pipeline plus Accel-Sim's trace infrastructure and base Blackwell opcodes, adding microbenchmark calibration, opt-in per-architecture mechanisms, counter export, \PowerName{}, and selective replay.

Each dimension uses a headline metric alongside table auxiliaries. (i)~\emph{Timing} uses offset-corrected \emph{per-kernel \gls{ape}}, its mean (\gls{mape}), and \emph{app-pair inversions}, plus unweighted per-app \gls{mape}/\gls{medape} (since Floyd--Warshall contributes \MetricFloydWarshallLaunches/\MetricPrimaryLaunches{} launches). (ii)~\emph{Power} uses \emph{full-simulation \gls{mape}} from $(N_s,T_s)$ with $(N_h,T_h)$ for attribution; steady-state simulations pre-warm L2 to match continuous silicon loops. (iii)~\emph{2-D Pareto evaluation} compares predicted frontier $F_{\mathrm{pred}}$ against silicon $F_{\mathrm{hw}}$ (defaulting to \gls{hv} coverage and \gls{edp} regret): \textbf{F1} is $2|F_{\mathrm{hw}}\cap F_{\mathrm{pred}}|/(|F_{\mathrm{hw}}|+|F_{\mathrm{pred}}|)$; \textbf{\gls{hv} coverage}~\cite{zitzler1999multiobjective} evaluates $F_{\mathrm{pred}}$ at measured coordinates (min--max normalized, reference $(1.1,1.1)$) relative to $F_{\mathrm{hw}}$; \textbf{\Gls{adrs}}~\cite{palermo2009respir} is $|F_{\mathrm{hw}}|^{-1}\sum_{u \in F_{\mathrm{hw}}} \min_{v \in F_{\mathrm{pred}}} \max_{a} \max\{0, (v_a - u_a)/u_a\}$ over predicted coordinates $v$; and \textbf{\gls{edp} regret} is the measured \gls{edp} excess of the predicted minimum-\gls{edp} pick over the true minimum.

%% file: tables/tab_platforms.tex
\begin{table*}[t]
  \centering
  \caption{Target Hardware Platforms, Locked Operating Clocks, Power-Measurement Scopes, and Fixed Launch Offset ($D$).}
  \label{tab:platforms}
  \scriptsize
  \begin{tblr}{
    width = \textwidth,
    colspec = {X[1.34,l,m] X[1.06,l,m] X[1.12,l,m] X[0.98,l,m] X[1.28,l,m] X[0.72,r,m]},
    row{1} = {font=\bfseries},
    rowsep = 0.8pt,
    colsep = 3.5pt,
  }
    \toprule
    Platform (Class) & Arch.\ / \acrshortpl{sm} & L2 / Memory & Locked Clocks (GPU / Mem, MHz) & Power-Measurement Scope & Fixed $D$ (\si{\nano\second}) \\
    \midrule
    A100 PCIe 40\,GB (Datacenter) & Ampere \texttt{sm\_80} / 108 & 40\,MiB / 40\,GB HBM2 & 1200 / 1215 & \acrshort{nvml} whole-board & 761.3 \\
    RTX 3090 Ti (Discrete) & Ampere \texttt{sm\_86} / 84 & 6\,MiB / 24\,GB GDDR6X & 1500 / 10501 & \acrshort{nvml} whole-board & 595.3 \\
    RTX 4090 (Discrete) & Ada \texttt{sm\_89} / 128 & 72\,MiB / 24\,GB GDDR6X & 1500 / 10251 & \acrshort{nvml} whole-board & 814.3 \\
    RTX 5090 (Discrete) & Blackwell \texttt{sm\_120} / 170 & 96\,MiB / 32\,GB GDDR7 & 1492 / 13801 & \acrshort{nvml} whole-board & 1138.3 / 917.8\textsuperscript{*} \\
    Jetson AGX Thor (Edge \acrshort{soc}) & Blackwell \texttt{sm\_110} / 20 & 32\,MiB / 128\,GB LPDDR5X & 1206 / 4266 (\acrshort{emc}) & INA3221 3 rails + carrier-board INA238 VIN & 807.3 \\
    \bottomrule
  \end{tblr}
  \par\vspace{2pt}
  \raggedright\scriptsize\textsuperscript{*}Equal-weight mean across two warm-up microbenchmark chain lengths of the residual time outside the in-kernel timing window; $D$ depends on simulator build and configuration. On RTX~5090, all-width posted-store retirement (control, where 32/64-bit timestamp stores retire into drain) yields \SI{\MetricBlackwellSectorDelay}{\nano\second} vs.\ \SI{\MetricBlackwellByteDelay}{\nano\second} for the primary byte-width posted-store configuration.
\end{table*}

%% file: tables/tab_workloads.tex
\begin{table}[t]
  \centering
  \caption{Calibration and Evaluation Workload Suites.}
  \label{tab:workloads}
  \scriptsize
  \begin{tblr}{
    width = \columnwidth,
    colspec = {X[0.82,l,m] X[0.78,r,m] X[1.40,l,m]},
    row{1} = {font=\bfseries},
    rowsep = 0.8pt,
    colsep = 3pt,
  }
    \toprule
    Workload Suite & Scope / Size & Composition \\
    \midrule
    Microbenchmarks & ${\sim}$390--1079 / GPU & 17-subsystem timing/power microbenchmarks + neg.\ controls (calibration only) \\
    Screening Suite & 18 apps / 261 launches & A100 scored launches from Rodinia, Parboil, Pannotia, ISPASS-2009, CUTLASS \\
    Primary Timing & 25 apps / 544\textsuperscript{*} & Primary 5-\acrshort{gpu} suite (24/544 3090~Ti; 25/546 4090; 23/532 Thor\textsuperscript{\dag}) \\
    Impl.--Clock Proxy Spaces & (10 GEMM + 8 stencil) $\times$ clocks & A100/4090/5090 (3 clocks, 54 pts each), 3090~Ti (5 clocks, 90 pts), Thor (4$\times$2 GPU$\times$EMC clocks, 144 pts + 72 fixed (4 kernels $\times$ 6$\times$3 clocks)) \\
    AccelWattch/G-Power & 25--26 kernels & Published AccelWattch/G-Power kernel set (3090~Ti \& 4090 aligned) \\
    \bottomrule
  \end{tblr}
  \par\vspace{2pt}
  \raggedright\scriptsize\textsuperscript{*}A100 and RTX~5090 count. On RTX~3090~Ti, omitting DeepBench 4096 removes two launches and DeepBench 2560 adds two. \textsuperscript{\dag}Two DeepBench FP16 matrix-multiplication binaries requiring cluster launch control are excluded on Thor; no short kernels are dropped on any \acrshort{gpu}.
\end{table}

%% file: sections/08-evaluation.tex
\section{Experimental Results and Ablation}
\label{sec:evaluation}

\input{tables/tab_timing_fivegpu}

\input{tables/tab_timing_3090ti}

\subsection{Timing Accuracy and Baseline Comparisons}
\label{sec:eval-timing}

\begin{figure*}[t]
  \centering
  \includegraphics[width=\textwidth]{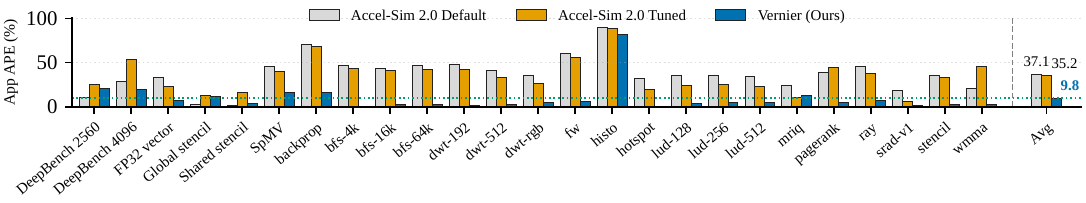}
  \caption{A100 runtime \acrshort{ape} for \MetricPrimaryApps{} applications on identical traces after launch correction (dotted line: \SI{\MetricApeHitBand}{\percent} \acrshort{ape}). Avg gives each application equal weight.}
  \label{fig:per-app-bars}
\end{figure*}

Across five platforms, corrected kernel \gls{mape} is \MetricTimingLow--\MetricTimingHigh\% and unweighted application \gls{mape} is \MetricAppTimingLow--\MetricAppTimingHigh\% (\Cref{tab:timing-fivegpu}). Grouping all 2,710 launches by raw hardware duration shows where subtracting $D$ matters most. Each cell gives the launch count and kernel MAPE (\%) before (raw, $D{=}0$) and after offset correction ($-D$).
\par
\begin{figure}[t]
  \centering
  \includegraphics[width=\columnwidth]{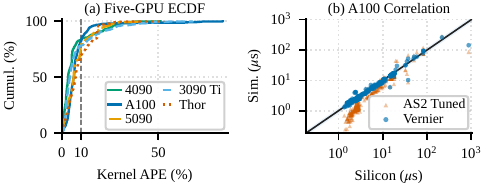}
  \caption{Timing error distribution and A100 correlation. (a)~Five-\acrshort{gpu} kernel \acrshort{ape} \acrshort{ecdf} (\SIrange{\MetricEcdfLow}{\MetricEcdfHigh}{\percent} within \SI{\MetricApeHitBand}{\percent} on discrete/datacenter cards; \SI{\MetricThorEcdfHit}{\percent} on Thor). (b)~A100 log--log scatter over \MetricPrimaryLaunches{} kernels ($\pm\MetricApeHitBand\%$ band): \SysName{} (\SI{\MetricAHundredKernel}{\percent}) vs.\ AS2 Tuned (\SI{\MetricAsTunedKernel}{\percent}).}
  \label{fig:timing-pair}
\end{figure}

\smallskip
{\centering\scriptsize
\begin{tabular}{@{}lrr@{}}
\toprule
GPU & $<5\,\mu$s ($n$, raw $\to$ corrected) & $\geq5\,\mu$s ($n$, raw $\to$ corrected)\\
\midrule
A100 & 353, $26.81\to7.48$ & 191, $12.22\to7.69$\\
3090 Ti & 372, $25.92\to9.40$ & 172, $5.27\to4.34$\\
4090 & 374, $38.39\to6.53$ & 172, $11.09\to5.58$\\
5090 & 368, $43.96\to7.25$ & 176, $14.37\to8.62$\\
Thor & 323, $25.49\to7.30$ & 209, $13.85\to10.66$\\
\bottomrule
\end{tabular}\par}\smallskip
Excluding \MetricFwExcluded{} Floyd--Warshall launches per platform, corrected kernel MAPE (with remaining launch counts) is \MetricAHundredNoFwMape\% (A100, \MetricAHundredNoFwLaunches), \MetricRtxThreeZeroNoFwMape\% (RTX~3090~Ti, \MetricRtxThreeZeroNoFwLaunches), \MetricRtxFourZeroNoFwMape\% (RTX~4090, \MetricRtxFourZeroNoFwLaunches), \MetricBlackwellNoFwMape\% (RTX~5090, \MetricBlackwellNoFwLaunches), and \MetricThorNoFwMape\% (AGX Thor, \MetricThorNoFwLaunches).
In the \gls{ecdf} of \Cref{fig:timing-pair}(a), AGX Thor has the lowest fraction within \SI{\MetricApeHitBand}{\percent} \gls{ape} (\MetricThorEcdfHit\% vs.\ \MetricEcdfLow--\MetricEcdfHigh\% on other cards), though its 95th-percentile \gls{ape} (\MetricThorPnineFiveApe\%) stays below RTX~3090~Ti (\MetricRtxThreeZeroPnineFiveApe\%) and RTX~4090 (\MetricRtxFourZeroPnineFiveApe\%). Median error falls from \MetricRawMedianLow--\MetricRawMedianHigh\% to \MetricAdjustedMedianLow--\MetricAdjustedMedianHigh\%.

On A100, AS2 Default's \MetricAsLaunchCycles-cycle modeled launch (\SI{\MetricAsLaunchTime}{\micro\second} at \SI{\MetricAsClock}{\mega\hertz} vs.\ \SI{\MetricAHundredOffset}{\micro\second} measured) masks execution underestimation: at $D{=}0$, launch subtraction raises kernel \gls{mape} from \MetricAsDefaultRaw\% to \MetricAsDefaultRawNoLaunch\%; at $-D$, it shifts error from \MetricAsDefaultOffsetRaw\% to \MetricAsDefaultAdjusted\%. In \Cref{fig:per-app-bars}, \SysName{} reaches \MetricAHundredKernel\% kernel and \MetricAHundredApp\% unweighted app \gls{mape}, over $\MetricAsKernelImprovement\times$ and $\MetricAsAppImprovement\times$ below AS2 Tuned (\MetricAsTunedKernel\% kernel, \MetricAsTunedApp\% app; Default \MetricAsOfficialApp\%); only \texttt{histo} remains a shared outlier from atomic contention. In \Cref{fig:timing-pair}(b), \SysName{} tracks $y{=}x$ across nearly three orders of magnitude (\SIrange{\MetricAOneHundredSpanLow}{\MetricAOneHundredSpanHigh}{\micro\second}), whereas AS2 Tuned underpredicts short kernels.

Across A100 and RTX~3090~Ti (\Cref{tab:timing-fivegpu}~Part~B, \Cref{tab:timing-3090ti}~Part~A, \Cref{fig:inversions-slicing}(a)), \SysName{} lowers offset-corrected kernel error by $\MetricBaselineKernelImprovementLow$--$\MetricBaselineKernelImprovementHigh\times$ over execution-only baselines (incl.\ launch-subtracted AS2) and cuts inversions from \MetricAHundredAsInversionsRateLow--\MetricAHundredAsInversionsRateHigh\% (\MetricAHundredAsInversionsLow--\MetricAHundredAsInversionsHigh) to \MetricAHundredInversionsRateVernier\% (\MetricAHundredInversionsVernier) on A100 and \MetricInversionsRateLow--\MetricInversionsRateHigh\% (\MetricInversionsLow--\MetricInversionsHigh) to \MetricInversionsRateVernier\% (\MetricInversionsVernier) on RTX~3090~Ti. Under raw $D{=}0$ (\Cref{tab:timing-3090ti}~Part~B), AS2 Tuned with modeled launch achieves lower kernel \gls{mape} (\MetricAsTwoRawPairedKernel\% vs.\ \MetricRtxThreeZeroRawPairedKernel\% for execution-only \SysName{}), yet \SysName{} halves app \gls{mape} (\MetricRtxThreeZeroRawPairedApp\% vs.\ \MetricAsTwoRawPairedApp\%) and cuts inversions (\MetricRawInversionsVernier{} vs.\ \MetricAsTwoRawPairedInversions). Application Spearman $\rho$ reaches \MetricFiveGpuRhoLow--\MetricFiveGpuRhoHigh{} across all five \glspl{gpu} (\MetricNewArchInversionsLow--\MetricNewArchInversionsHigh{} inversions on the three newer cards); sub-5\,$\mu$s clustering slightly lowers per-kernel $\rho$ on RTX~3090~Ti without affecting app order.

Tuning baselines in isolation on RTX~3090~Ti confirms hidden cancellation. AS1's \MetricAsOneDefaultClock\,MHz default clock masks low cycle counts: on the first Floyd--Warshall launch, default predicts \SI{\MetricFwDefaultTime}{\nano\second} and tuned predicts \SI{\MetricFwTunedTime}{\nano\second} vs.\ \SI{\MetricFwMeasuredTime}{\nano\second} measured. On RTX~3090~Ti, AS2 improves over default, yet lower tuned execution latencies leave subcore front-end stalls uncompensated, cutting this launch from \MetricFwMatchedCycles{} to \MetricFwTunedCycles{} cycles at matched clocks and raising kernel \gls{mape} above clock matching alone.

\paragraph*{Microarchitectural Counter Fidelity}
Warm-cache \gls{ncu} counters (\MetricWarpPairsLow--\MetricWarpPairsHigh{} launches/\gls{gpu}) track internal activity alongside timing, though counter agreement does not rule out internal cancellation elsewhere. Across all five \glspl{gpu}, warp-instruction \gls{mape} stays below \MetricWarpHigh\% (\gls{medape} \MetricWarpMedian\%), except a matched \texttt{srad-v1} launch falling \MetricSradBlackwellWarp--\MetricSradAHundredWarp\% short on A100, RTX~4090, and RTX~5090. On discrete/datacenter cards, L1 write sectors, non-bypass L1 read sectors, and L1 hit rates stay within \MetricLoneWrite\%, \MetricLoneReadLow--\MetricLoneReadHigh\%, and \MetricLoneHitLow--\MetricLoneHitHigh\%, while L2 read sectors stay within \MetricLtwoReadLow--\MetricLtwoReadHigh\% on RTX cards (\MetricAHundredLtwoRead\% on A100 via non-bypass \gls{l1d} misses). Conversely, non-zero DRAM-write pairs (\MetricDramAdaPositive--\MetricDramBlackwellPositive{} launches on the four cards) show \MetricDramWriteLow--\MetricDramWriteHigh\% \gls{mape}, reflecting writeback and observation-window differences. Simulated warp \gls{ipc} matches Nsight Systems duration-derived \gls{ipc} within \MetricNsysIpcLow--\MetricNsysIpcHigh\% and \gls{ncu} active-cycle \gls{ipc} over $\ge\SI{\MetricNcuIpcMinimumTime}{\micro\second}$ launches (\MetricNcuIpcPairsLow--\MetricNcuIpcPairsHigh/card, incl.\ \MetricRtxThreeZeroNcuIpcPairs{} on RTX~3090~Ti) within \MetricNcuIpcLow--\MetricNcuIpcHigh\%.

\subsection{Cross-Platform Power Accuracy and Error Decomposition}
\label{sec:eval-power}

\begin{figure}[t]
  \centering
  \includegraphics[width=\columnwidth]{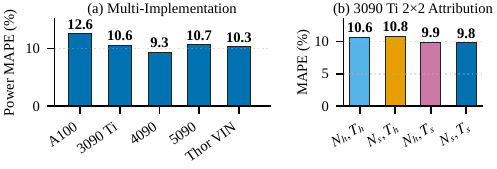}
  \caption{Cross-platform power accuracy and error attribution. (a)~Full-simulation power \acrshort{mape} on five multi-implementation spaces (\SIrange{\MetricPowerLow}{\MetricPowerHigh}{\percent}), including only the 144 multi-implementation VIN points on Thor. (b)~RTX~3090~Ti \MetricPowerTwoByTwoPoints-point 2$\times$2 attribution ($\MetricPowerMeasuredBoth\% \to \MetricPowerSimEvents\%$ swapping in simulated counts).}
  \label{fig:power-pair}
\end{figure}

\input{tables/tab_power_fivegpu}

In \Cref{fig:power-pair}(a), full-simulation power \gls{mape} ranges from \MetricRtxFourZeroPower\% on RTX~4090 to \MetricAHundredParetoPower\% on A100. RTX~3090~Ti and 5090 yield \MetricRtxThreeZeroPower\% and \MetricBlackwellPower\%. Thor VIN error is \MetricThorMultiPower\% on 144 points (80 \gls{gemm}, 64 stencil) and \MetricThorFixedPower\% on 72 fixed-kernel points (two fixed stencils, one fixed GEMM, and one FP16 GEMV), giving \MetricThorVinPower\% over all 216 (\Cref{tab:power-fivegpu}). In a separate four-point cross-generation test with warm L2 on RTX~3090~Ti, unchanged AccelWattch XML yields \MetricSharedXml\% versus \MetricWarmLTwoPower\% for \PowerName{}.

\emph{Sensitivity.} Fixing active duty cycle to unity changes only Thor's full-simulation \gls{mape} (\MetricThorDutyBase\% to \MetricThorDutyOne\%, $\MetricThorDutyDelta$\,pp) and leaves all 52 \gls{hv} scores unchanged (\MetricDutyHvDelta\,pp). Holding each die at its calibration reference temperature (31--53\,$^\circ$C) shifts full-simulation \gls{mape} by $\MetricAHundredTempDelta$, $\MetricRtxThreeZeroTempDelta$, $\MetricRtxFourZeroTempDelta$, $\MetricBlackwellTempDelta$, and $\MetricThorTempDelta$\,pp (\Cref{tab:platforms} order), leaving \gls{hv} unchanged in 22/26 full-simulation cases (47/52 overall; max shift $\MetricThorTempHvDelta$\,pp on Thor FP16 GEMV).

Removing only the five ridge ordering constraints leaves weights nonnegative and barely shifts independent \gls{dvfs} board \gls{mape} (RTX~3090~Ti \MetricRtxThreeZeroOrderedDvfs\% to \MetricRtxThreeZeroUnorderedDvfs\%, A100 \MetricAHundredOrderedDvfs\% to \MetricAHundredUnorderedDvfs\%), yet both unconstrained fits assign higher energy to L2 read hits than misses, and unconstrained A100 also inverts L1D read-hit and read-miss energies.

Comparing $(N_h,T_h)$ against $(N_s,T_s)$ highlights two interactions. Full simulation narrows RTX~4090 signed bias (\MetricRtxFourZeroMeasuredBias\% $\to$ \MetricRtxFourZeroSimBias\%). On RTX~5090, $(N_h,T_h)$ overestimates \gls{gemm} ($\MetricBlackwellGemmBias\%$) and stencil ($\MetricBlackwellStencilBias\%$); full simulation raises \gls{gemm} \gls{mape} (\MetricBlackwellMeasGemmPower\% $\to$ \MetricBlackwellSimGemmPower\%) while lowering stencil (\MetricBlackwellMeasStencilPower\% $\to$ \MetricBlackwellSimStencilPower\%) because positive duration residuals pull dynamic power ($P \propto 1/T$) down ($r{=}\MetricBlackwellStencilCancelR$), masking energy error until the 2-D check (\Cref{sec:eval-pareto}). On AGX Thor, large HW-counter errors on \texttt{VDD\_CPU\_SOC\_MSS} (\MetricThorCpuMeasuredPower\%), \texttt{VIN\_SYS\_5V0} (\MetricThorFiveVoltMeasuredPower\%), and \texttt{INA238 VIN} (\MetricThorVinMeasuredPower\%) coincide with elevated system-memory proxy traffic: even under warm-cache application replay (skipping initial launches with cache-flushing disabled), lacking a dedicated DRAM counter yields roughly \MetricThorNcuSystemMemReadMb\,MB read and \MetricThorNcuSystemMemWriteMb\,MB write proxy traffic on representative L2-resident stencils, whereas warm-L2 simulation records zero DRAM reads across all 144 multi-implementation points and cuts errors to \MetricThorCpuPower\%, \MetricThorFiveVoltPower\%, and \MetricThorVinPower\% (distinct from CUDA~13.2 lazy loading in \Cref{sec:eval-ablation}).

\Cref{fig:power-pair}(b) spans the full RTX~3090~Ti steady-state sweep (fixed workloads and reduced memory clocks; \Cref{tab:power-fivegpu} covers the \MetricRtxThreeZeroPowerPoints{} nominal-clock multi-implementation points). Over the \MetricPowerTwoByTwoPoints{} shared points in \Cref{eq:power-decomp}, swapping in simulated counts at fixed duration shifts \gls{mape} by only $\MetricPowerEventsDelta$\,pp (\MetricPowerMeasuredBoth\% $\to$ \MetricPowerSimEvents\%; full simulation reaches \MetricPowerSimBoth\%). On AccelWattch/G-Power kernels (\Cref{tab:power-fivegpu}), common-support HW-counter vs.\ full-simulation \gls{mape} is \MetricRtxFourZeroLiteratureCommonNcu\% vs.\ \MetricRtxFourZeroLiteratureSim\% (\MetricRtxFourZeroLiteratureSimPoints{} kernels, RTX~4090; \MetricRtxFourZeroLiteratureMeasured\% over \MetricRtxFourZeroLiteratureMeasuredPoints{} steady HW-counter kernels) and \MetricRtxThreeZeroLiteratureCommonNcu\% vs.\ \MetricRtxThreeZeroLiteratureSim\% (\MetricRtxThreeZeroLiteratureSimPoints{} kernels, RTX~3090~Ti; \MetricRtxThreeZeroLiteratureMeasured\% over \MetricRtxThreeZeroLiteratureMeasuredPoints{} HW-counter kernels), vs.\ roughly \MetricGPowerLiteratureError\% read from G-Power's published figure~\cite{gpower} on a distinct \MetricRtxFourZeroLiteratureGPowerTotal-kernel RTX~4090 set.

Finally, \Cref{fig:dse-solver}(b) ablates \Cref{eq:ordered-ridge} on held-out sets of \MetricOlsNodTotal{} RTX~3090~Ti applications and \MetricOlsAHundredTotal{} A100 \gls{dvfs} points (under a fixed pre-final A100 timing config). Unconstrained \gls{ols} produces \MetricOlsNodFittedNegatives/18 and \MetricOlsAHundredFittedNegatives/18 negative fitted weights (\MetricOlsNodNegatives{} and \MetricOlsAHundredNegatives{} incl.\ derived parameters), leaving only \MetricOlsNodValid/\MetricOlsNodTotal{} and \MetricOlsAHundredValid/\MetricOlsAHundredTotal{} physically valid predictions (within regulator-efficiency bounds). \Gls{nnls} removes negatives yet violates \MetricNnlsOptViolations{} of the five optimization constraints per \gls{gpu} (\MetricNnlsInversions{} violations/\gls{gpu} under the extended post-fit check of eight checks on RTX~3090~Ti and seven on A100). \PowerName{} eliminates all ordering violations with the lowest blind error (\MetricNnlsNodMape\% $\to$ \MetricVernierNodMape\% on RTX~3090~Ti; \MetricNnlsAHundredMape\% $\to$ \MetricVernierAHundredMape\% on A100).

\subsection{2-D Pareto Evaluation and Unified-Memory Scope Analysis}
\label{sec:eval-pareto}

\begin{figure*}[t]
  \centering
  \includegraphics[width=\textwidth]{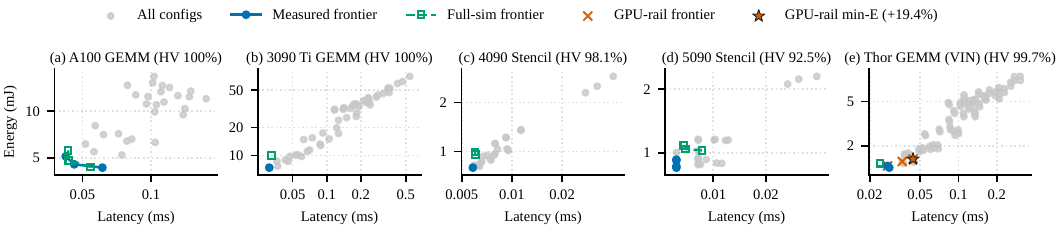}
  \caption{2-D energy--latency Pareto frontiers across all five \acrshortpl{gpu} (log--log, shared top legend); \acrshort{hv} coverage evaluates predicted picks at measured silicon coordinates.
  (a)~A100 \acrshort{gemm} ($N{=}\MetricAHundredGemmPoints$, F1 $=\MetricAHundredGemmFOneShort$, \SI{\MetricAHundredGemmRegret}{\percent} regret);
  (b)~RTX~3090~Ti \acrshort{gemm} ($N{=}\MetricRtxThreeZeroGemmPoints$, F1 $=\MetricRtxThreeZeroGemmFOneShort$);
  (c)~RTX~4090 Stencil ($N{=}\MetricRtxFourZeroStencilPoints$, \SI{\MetricRtxFourZeroStencilHvPct}{\percent} \acrshort{hv}, \SI{\MetricRtxFourZeroStencilRegret}{\percent} regret);
  (d)~RTX~5090 Stencil (\SI{\MetricBlackwellStencilHv}{\percent} \acrshort{hv}, \SI{\MetricBlackwellStencilRegret}{\percent} regret);
  (e)~AGX Thor \acrshort{gemm} ($N{=}\MetricThorGemmPoints$, \texttt{INA238 VIN}): single-\texttt{VDD\_GPU} picks (orange crosses; star adds $\MetricThorGemmPenalty\%$ VIN energy) vs.\ full-simulation board-input estimation (\SI{\MetricThorGemmHv}{\percent} \acrshort{hv}, \SI{\MetricThorGemmRegret}{\percent} regret).}
  \label{fig:pareto-quad}
\end{figure*}

\input{tables/tab_pareto_summary}

\begin{figure}[t]
  \centering
  \includegraphics[width=\columnwidth]{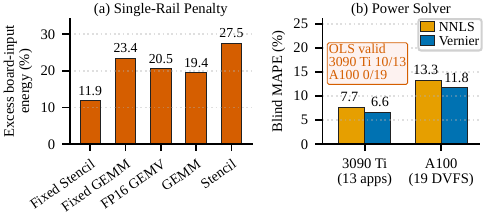}
  \caption{Thor supply-rail penalty and solver ablation. (a)~Excess \texttt{INA238 VIN} energy on AGX Thor across all \MetricThorTotalFamilies{} families under minimum-\texttt{VDD\_GPU} selection (\SIrange[retain-explicit-plus=true]{\MetricThorPenaltyLow}{\MetricThorPenaltyHigh}{\percent}). (b)~Solver ablation on held-out RTX~3090~Ti (\MetricOlsNodTotal{} applications) and A100 (\MetricOlsAHundredTotal{} \acrshort{dvfs} points): \acrshort{nnls} incurs \MetricNnlsOptViolations{} optimization (\MetricNnlsInversions{} extended) order violations/\acrshort{gpu}; \acrshort{ols} yields \MetricOlsNodValid/\MetricOlsNodTotal{} and \MetricOlsAHundredValid/\MetricOlsAHundredTotal{} physically valid predictions.}
  \label{fig:dse-solver}
\end{figure}

Across \gls{gemm} spaces (\Cref{fig:pareto-quad}(a)--(b), \Cref{tab:pareto-summary}), full simulation recovers \MetricDseHvHigh\% $(E,T)$ \gls{hv} with \MetricAHundredGemmRegret\% \gls{edp} regret across A100, RTX~3090~Ti, RTX~4090, and RTX~5090 (exact F1 \MetricAHundredGemmFOne{} on the first three). In RTX~3090~Ti's \MetricRtxThreeZeroPowerPoints-point nominal-memory space, one-column shared-memory padding removes bank conflicts, raising power (\SI{\MetricRtxThreeZeroPaddingPowerBefore}{\watt} $\to$ \SI{\MetricRtxThreeZeroPaddingPowerAfter}{\watt}) while cutting latency (\SI{\MetricRtxThreeZeroPaddingTimeBefore}{\micro\second} $\to$ \SI{\MetricRtxThreeZeroPaddingTimeAfter}{\micro\second}) to save \SI{\MetricRtxThreeZeroPaddingSaved}{\milli\joule} on silicon (simulated $\Delta E{=}\SI{\MetricRtxThreeZeroPaddingSimDelta}{\milli\joule}$).

In contrast, \Cref{fig:pareto-quad}(c)--(d) show \Cref{cor:2d-pareto}'s knee sensitivity on tightly spaced stencils. On RTX~4090, a \MetricRtxFourZeroStencilTime\% 24-point stencil latency \gls{mape} shifts the predicted frontier from the sole measured optimum ($|F_{\mathrm{hw}}|{=}1$) to two nearby shared-memory variants (F1 $\MetricRtxFourZeroStencilFOne$, \MetricRtxFourZeroStencilHvPct\% \gls{hv}, regret \MetricRtxFourZeroStencilMeasuredRegret\% $\to$ \MetricRtxFourZeroStencilRegret\%). On RTX~5090, hardware measures burst periods (\MetricBlackwellStencilClockRelaxed/\MetricBlackwellStencilTotal{} points retained at $\ge\MetricBlackwellStencilClockMin\%$ steady clock) while simulation evaluates the second launch at requested clocks; \SI{\MetricBlackwellStencilTick}{\micro\second} burst-period quantization and opposing relative timing errors coincide with \MetricBlackwellStencilRegret\% \gls{edp} regret (F1 \MetricBlackwellStencilFone), while \gls{hv} stays \MetricBlackwellStencilHv\% (\Cref{tab:pareto-summary}~*).

On AGX Thor (\Cref{fig:pareto-quad}(e), \Cref{fig:dse-solver}(a)), silicon \texttt{VDD\_GPU} and \texttt{INA238 VIN} frontiers share only $\MetricThorJaccardLow$--$\MetricThorJaccardHigh$ Jaccard overlap on \MetricThorLowOverlapFamilies/\MetricThorTotalFamilies{} families: single-\texttt{VDD\_GPU} picks favor lower clocks that prolong off-\gls{gpu} draw, adding \SIrange[retain-explicit-plus=true]{\MetricThorPenaltyLow}{\MetricThorPenaltyHigh}{\percent} board-input energy across all \MetricThorTotalFamilies{} families. Modeling \texttt{INA238 VIN} recovers \MetricThorHvLow--\MetricThorHvHigh\% \gls{hv} and \MetricThorGemmRegret\% \gls{edp} regret on \MetricThorZeroRegretFamilies/\MetricThorTotalFamilies{} families (on FP16 GEMV, board-input F1 is \MetricThorGemvPowerFone/\MetricThorGemvEnergyFone{} with \MetricThorGemvRegret\% regret vs.\ \gls{gpu}-rail F1 \MetricThorGemvGpuEnergyFone).

\subsection{Ablations, Selective-Replay Speedup, and Representative Mechanisms}
\label{sec:eval-ablation}

\begin{figure}[t]
  \centering
  \includegraphics[width=\columnwidth]{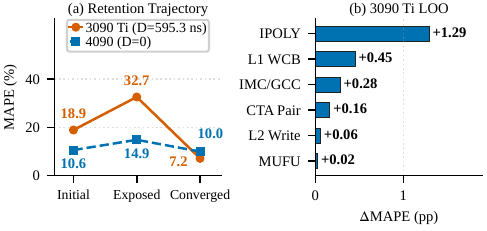}
  \caption{Error-exposure trajectories and leave-one-out ablation. (a)~The RTX~3090~Ti trajectory ($D{=}\SI{\MetricRtxThreeZeroLaunchDelay}{\nano\second}$) reaches \MetricConstSfuConverged\% after constant-cache and \acrshort{sfu} calibration (prior to subsequent suite additions yielding \MetricRtxThreeZeroKernel\% in \Cref{tab:timing-fivegpu}); RTX~4090 reports raw error ($D{=}0$) prior to wide-L2 and posted-store updates. (b)~RTX~3090~Ti leave-one-out ablation ($D{=}\SI{\MetricRtxThreeZeroLaunchDelay}{\nano\second}$, Primary Timing Suite).}
  \label{fig:cancel-loo}
\end{figure}

\begin{figure}[t]
  \centering
  \includegraphics[width=\columnwidth]{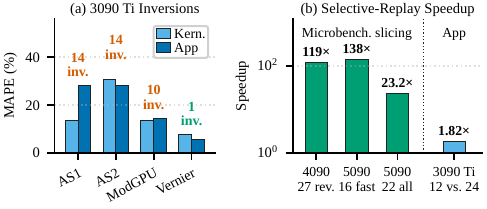}
  \caption{Ranking inversions and selective-replay speedup. (a)~On RTX~3090~Ti ($-D$), AS1 Default, AS2 Tuned (launch-subtracted), and ModGPU Tuned invert \MetricPlottedInversionsMin--\MetricPlottedInversionsMax{} pairs vs.\ \MetricInversionsVernier{} for \SysName{}. (b)~Extrapolated microbenchmark speedups (teal, RTX~5090 fast targeted and all revisions) and measured 3090~Ti application speedup (blue, 12/24 sliced vs.\ 24/24 full, log scale).}
  \label{fig:inversions-slicing}
\end{figure}

\paragraph*{Exposing Cancellation (\Cref{sec:theory-nullspace})}
Both trajectories in \Cref{fig:cancel-loo}(a) show the non-monotonic spike consistent with \Cref{sec:theory-nullspace}. On RTX~3090~Ti, aligning synthetic constant banks to disjoint 128\,B intervals with unified \texttt{LDC}/\gls{imc} phase raises \gls{mape} from \MetricConstSfuInitial\% to \MetricConstSfuExposed\% by unmasking \gls{gcc} refill and \gls{sfu} queueing biases before fixes lower it to \MetricConstSfuConverged\%. On RTX~4090 (\Cref{fig:motivation}(c), \Cref{fig:cancel-loo}(a)), microbenchmark calibration moves raw \gls{mape} from \MetricAdaRawInitial\% through \MetricAdaRawExposed\% to \MetricAdaRawConverged\%; wide L2 ports unmask $D$ (\MetricAdaMatchedRaw\% raw, \MetricAdaMatchedAdjusted\% corrected), and byte-width posted-store retirement (1\,B \texttt{STG.E.U8}) reaches \MetricRtxFourZeroPrimaryRaw\% raw and \MetricRtxFourZeroKernel\% corrected (\Cref{tab:timing-fivegpu}).

\paragraph*{Leave-One-Out Ablation}
In \Cref{fig:cancel-loo}(b), CTA Pair denotes paired CTA dispatch on GA102 and L2 Write denotes L2 write-stall modeling. On the Primary Timing Suite, the largest RTX~3090~Ti gains come from bijective IPOLY L2 hashing ($\MetricIpolyLoo$\,pp, removing false hotspots on non-power-of-two L2 slices), a 128\,B \gls{sm}-level L1 write-combining buffer (WCB, aggregating weak global stores), and the \gls{imc}/\gls{gcc} constant-cache model ($\MetricImcLoo$\,pp).

\paragraph*{Unified-Memory Contention Ablation}
Without CPU traffic on AGX Thor, Primary Timing and \MetricThorPowerPoints-point power runs reproduce pre-revision counts identically; disabling seven Thor cache/shared-memory mechanisms lowers raw \gls{mape} (\MetricThorUmRawBefore\% $\to$ \MetricThorUmRawAfter\%) yet worsens offset-corrected \gls{mape} (\MetricThorUmAdjustedBefore\% $\to$ \MetricThorUmAdjustedAfter\%, \MetricThorUmPaired{} paired launches; \MetricThorPrimaryLaunches{} total in \Cref{tab:timing-fivegpu}), exposing offset cancellation. Under CPU--\gls{gpu} contention, DRAM dilation $1/(1-f)$ (CPU-occupied fraction $f \in [0,1)$) and a dirty-line coherence offset cut pointer-chase latency \gls{mape} from \MetricThorUmCalBefore\% to \MetricThorUmCalAfter\% (isolated) and \MetricThorUmDoseBefore\% to \MetricThorUmDoseAfter\% (\MetricThorBwWriteCores-core contention and dirty lines). Under \MetricThorBwWriteCores-core writes, row conflicts push silicon slowdown to $\MetricThorBwWriteSlowdown\times$ (above the $1/(1-f)$ bound of $\MetricThorBwWriteBound\times$), giving peak \MetricThorBwMatchedMax/\MetricThorBwScreeningMax\,pp retained-bandwidth errors (full/short runs), whereas the \MetricThorBwHoldoutMib\,MiB streaming-read kernel retains \MetricThorBwSimRatio\% vs.\ \MetricThorBwHwRatio\% on silicon ($\MetricThorBwDiff$\,pp).

\paragraph*{Selective-Replay Speedup and Compatibility}
\Cref{fig:inversions-slicing}(b) compares sliced vs.\ extrapolated full microbenchmark replay (\SI{\MetricFullReplayPerRevMin}{\minute}/rev., excluding periodic complement checks). Across \MetricRtxFourZeroRevisions{} RTX~4090 revisions (\MetricRtxFourZeroReplayCount{} replays), selective replay takes \SI{\MetricRtxFourZeroSliceMinutes}{\minute} vs.\ \SI{\MetricRtxFourZeroFullHours}{\hour} extrapolated ($\MetricRtxFourZeroSpeedupPrecise\times$; \SI{\MetricRtxFourZeroTotalMinutes}{\minute} with tracing). RTX~5090 reaches $\MetricBlackwellFastSpeedup\times$ over \MetricBlackwellFastRevisions{} fast targeted revisions (11 opcode-scoped, 5 global I-cache/direct-$D$) and $\MetricBlackwellAllSpeedup\times$ across all \MetricBlackwellAllRevisions{}. On RTX~3090~Ti, sliced \texttt{MUFU} replay (12/24 apps, \MetricRtxThreeZeroAppReplaySliceSec\,s) runs $\MetricRtxThreeZeroSpeedup\times$ faster than a subsequent 24/24 full global revision (\MetricRtxThreeZeroAppReplayFullSec\,s). Across 271 Screening Suite kernels on RTX~3090~Ti (incl.\ auxiliary kernels), transcendental, constant-cache, and \gls{sfu}-queue edits skip \MetricSliceMufuSkipped, \MetricSliceGccSkipped, and \MetricSliceSfuSkipped{} kernels with identical cycle/instruction counts, while L1 WCB flush timeout triggers full replay. With opt-in toggles off, all \MetricBackwardIdentical/\MetricBackwardLaunches{} compatibility checks (22 \texttt{lud-128} launches/card across four earlier \glspl{gpu}) match identically.

\paragraph*{Representative Microarchitectural Mechanisms}
On AGX Thor, tensor \texttt{HMMA} measures \MetricThorHmmaLatency-cycle \gls{raw} latency and an \MetricThorHmmaInterval-cycle initiation interval (vs.\ \MetricThorHmmaPriorLatency-cycle prior, cutting tensor \gls{ape} from $\MetricThorHmmaInitialApe\%$ to $\le\MetricThorHmmaFinalApe\%$), while \MetricThorSharedBroadcastWidth-bit shared broadcasts coalesce into 2-cycle conflict-free service at $\MetricThorSharedBroadcast$ warp inst/cycle/\gls{sm} (vs.\ $\MetricThorSharedBroadcastPrior$ inherited). CUDA~13.2 lazy loading flushes pre-warmed 32\,MiB L2 on each symbol's first launch (\MetricThorFlushColdCycles{} cold vs.\ \MetricThorFlushWarmCycles{} warm cycles/load), modeled via first-launch L2 invalidation. On RTX~3090~Ti, per-\gls{gpc} shared constant tags with \SI{\MetricGccFillWidth}{\byte} refills (8 L2 sectors matching \gls{ncu}) and an 8-entry \gls{sfu} FIFO drive the drop to \MetricConstSfuConverged\% in \Cref{fig:cancel-loo}(a).

%% file: tables/tab_timing_fivegpu.tex
\begin{table*}[t]
  \centering
  \caption{Primary Timing MAPE / MedAPE. A100 and AS2 Use the Same \MetricPrimaryApps{} Apps and \MetricPrimaryLaunches{} Launches.}
  \label{tab:timing-fivegpu}
  \scriptsize
  \begin{tblr}{
    width = \textwidth,
    colspec = {X[1.82,l,m] X[0.74,c,m] X[1.06,r,m] X[0.92,r,m] X[1.06,r,m] X[0.92,r,m]},
    row{1} = {font=\bfseries},
    rowsep = 0.75pt,
    colsep = 3.5pt,
  }
    \toprule
    Platform / Configuration & Apps / Launches & \SetCell[c=2]{c}{Raw ($D{=}0$)} & & \SetCell[c=2]{c}{Offset-Corrected ($-D$ / launch-sub.\textsuperscript{*})} & \\
    \cmidrule[lr]{3-4}\cmidrule[lr]{5-6}
    & & Kernel MAPE / Med. (\%) & App MAPE / Med. (\%) & Kernel MAPE / Med. (\%) & App MAPE / Med. (\%) \\
    \midrule
    \SetCell[c=6]{l}{\textit{Part A: \SysName{} Across Five \acrshortpl{gpu} (Microbenchmark-Calibrated, Without Application Fitting)}} \\
    A100 PCIe 40\,GB & 25 / 544 & 21.69 / 25.85 & 16.59 / 13.84 & \textbf{7.56} / 6.19 & 9.75 / 4.78 \\
    RTX 3090 Ti & 24 / 544 & 19.39 / 26.89 & 9.97 / 6.33 & \textbf{7.80} / 4.18 & 5.87 / 4.00 \\
    RTX 4090 & 25 / 546 & 29.79 / 37.86 & 16.36 / 15.79 & \textbf{6.23} / 3.28 & 7.27 / 5.74 \\
    RTX 5090 (Byte Posted Store) & 25 / 544 & 34.39 / 43.30 & 20.00 / 18.20 & \textbf{7.70} / 6.17 & 11.19 / 6.85 \\
    Jetson AGX Thor (First-Launch L2 Flush) & 23 / 532 & 20.92 / 20.79 & 13.84 / 16.48 & \textbf{8.62} / 7.28 & 9.27 / 8.12 \\
    \midrule
    \SetCell[c=6]{l}{\textit{Part B: A100 Head-to-Head on Identical \MetricPrimaryApps{} Apps / \MetricPrimaryLaunches{} Launches (Accel-Sim~2.0 vs.\ \SysName{})}} \\
    AS2 Default\textsuperscript{*} & 25 / 544 & 33.33 / 36.10 & 23.15 / 21.10 & 50.17 / 59.18 & 37.07 / 35.79 \\
    AS2 Clock-Matched\textsuperscript{*} & 25 / 544 & 48.46 / 59.90 & 33.49 / 38.06 & 42.55 / 51.97 & 34.63 / 31.03 \\
    AS2 Tuned\textsuperscript{*} & 25 / 544 & 46.90 / 58.06 & 31.17 / 32.44 & 44.57 / 54.36 & 35.23 / 33.34 \\
    \textbf{\SysName{} (Ours)} & 25 / 544 & \textbf{21.69} / 25.85 & \textbf{16.59} / 13.84 & \textbf{7.56} / \textbf{6.19} & \textbf{9.75} / \textbf{4.78} \\
    \bottomrule
  \end{tblr}
  \par\vspace{2pt}
  \raggedright\scriptsize\textsuperscript{*}Accel-Sim~2.0 (AS2) columns pair raw silicon ($D{=}0$) with default AS2 output (including modeled launch) and offset-corrected silicon ($-D$) with launch-subtracted AS2 output. Upstream ModernGPU provides no validated A100 (\texttt{sm\_80}) configuration (\Cref{sec:related-timing}). On A100 (\MetricAHundredPairs{} pairs), \SysName{} reduces inversions from \MetricAHundredAsInversionsLow--\MetricAHundredAsInversionsHigh{} (AS2) to \MetricAHundredInversionsVernier.
\end{table*}

%% file: tables/tab_timing_3090ti.tex
\begin{table*}[t]
  \centering
  \caption{RTX~3090~Ti Baseline-Common Subset (\MetricClassicApps{} Public Apps, \MetricClassicLaunches{} Launches, \MetricClassicPairs{} Pairs) by Timing Window ($-D$ vs.\ $D{=}0$) and Launch Model.}
  \label{tab:timing-3090ti}
  \scriptsize
  \begin{tblr}{
    width = \textwidth,
    colspec = {X[1.92,l,m] X[1.10,r,m] X[1.10,r,m] X[1.04,r,m] X[0.68,r,m]},
    row{1} = {font=\bfseries},
    rowsep = 0.75pt,
    colsep = 3.5pt,
  }
    \toprule
    Simulator / Configuration & Kernel MAPE / Med.\ (\%) & App MAPE / Med.\ (\%) & Spearman $\rho$ (K / A) & Pair Inversions \\
    \midrule
    \SetCell[c=5]{l}{\textit{Part A: Offset-Corrected Execution-Only ($D{=}\SI{\MetricRtxThreeZeroLaunchDelay}{\nano\second}$; Accel-Sim~2.0 Launch-Subtracted)}} \\
    Accel-Sim~1.0 Default & 13.62 / 6.70 & 28.21 / 20.36 & 0.952 / 0.953 & 14 \\
    Accel-Sim~1.0 Tuned & 27.46 / 29.19 & 22.38 / 22.06 & 0.934 / 0.950 & 16 \\
    Accel-Sim~2.0 Tuned (launch-sub.) & 30.91 / 30.61 & 28.26 / 30.82 & 0.953 / 0.958 & 14 \\
    ModernGPU Default & 25.38 / 15.42 & 32.78 / 30.67 & 0.881 / 0.962 & 13 \\
    ModernGPU Clock-Matched & 18.87 / 8.70 & 25.58 / 27.30 & 0.881 / 0.961 & 13 \\
    ModernGPU Tuned & 13.46 / 9.04 & 14.50 / 13.61 & 0.905 / 0.977 & 10 \\
    \textbf{\SysName{} (Ours)} & \textbf{7.77} / \textbf{4.09} & \textbf{5.82} / \textbf{3.72} & 0.900 / \textbf{0.998} & \textbf{1} \\
    \midrule
    \SetCell[c=5]{l}{\textit{Part B: Raw Hardware Window ($D{=}0$, Including Hardware Launch Overhead)}} \\
    Accel-Sim~2.0 Tuned (with modeled launch) & \textbf{11.00} / \textbf{5.01} & 19.94 / 18.62 & 0.953 / 0.964 & 12 \\
    \textbf{\SysName{} (Ours, execution-only)} & 19.54 / 27.36 & \textbf{10.08} / \textbf{6.33} & 0.900 / \textbf{0.995} & \textbf{3} \\
    \bottomrule
  \end{tblr}
  \par\vspace{2pt}
  \raggedright\scriptsize Part~A aligns execution-only simulator outputs against offset-corrected silicon ($T_{\mathrm{hw}}{-}D$); Part~B compares against raw silicon ($D{=}0$), where Accel-Sim~2.0 includes modeled launch latency and \SysName{} outputs execution-only time.
\end{table*}

%% file: tables/tab_power_fivegpu.tex
\begin{table*}[t]
  \centering
  \caption{Power Accuracy by Scope. HW Counters Use $(N_h,T_h)$ and Full Simulation Uses $(N_s,T_s)$.}
  \label{tab:power-fivegpu}
  \scriptsize
  \begin{tblr}{
    width = \textwidth,
    colspec = {X[1.66,l,m] X[0.50,c,m] X[1.06,r,m] X[1.08,r,m] X[1.70,l,m]},
    row{1} = {font=\bfseries},
    rowsep = 0.75pt,
    colsep = 3.5pt,
  }
    \toprule
    Platform / Workload Family (Scope) & Pts & HW-Cnt.\ MAPE / Med.\ (\%) & Full-Sim.\ MAPE / Med.\ (\%) & Notes / Attribution \\
    \midrule
    A100 Multi-Impl.\ Space (\acrshort{nvml}) & 54 / 54 & 14.17 / 10.16 & 12.60 / 11.94 & GEMM \MetricAHundredSimGemmPower\% / Stencil \MetricAHundredSimStencilPower\% \\
    RTX 3090 Ti Multi-Impl.\ Space (\acrshort{nvml}) & 90 / 90 & 12.80 / 13.90 & 10.62 / 8.88 & GEMM \MetricRtxThreeZeroGemmPower\% / Stencil \MetricRtxThreeZeroStencilPower\% \\
    RTX 4090 Multi-Impl.\ Space (\acrshort{nvml}) & 54 / 54 & 14.59 / 12.42 & 9.32 / 8.32 & GEMM \MetricRtxFourZeroGemmPower\% / Stencil \MetricRtxFourZeroStencilPower\% \\
    RTX 5090 Multi-Impl.\ Space (\acrshort{nvml}) & 54 / 54 & 11.73 / 9.75 & 10.70 / 7.52 & GEMM \MetricBlackwellSimGemmPower\% / Stencil \MetricBlackwellSimStencilPower\% \\
    AGX Thor (\texttt{VDD\_GPU})\textsuperscript{\ddag} & 216 / 216 & 18.02 / 17.33 & 15.74 / 10.88 & Single \acrshort{gpu} rail only ($\rho{=}\MetricThorGpuPowerRho$) \\
    AGX Thor (\texttt{VDD\_CPU\_SOC\_MSS})\textsuperscript{\ddag} & 216 / 216 & 67.31 / 34.28 & 2.68 / 1.63 & Off-\acrshort{gpu} memory rail; ref.-clock counters \\
    AGX Thor (\texttt{VIN\_SYS\_5V0})\textsuperscript{\ddag} & 216 / 216 & 90.12 / 43.74 & 2.86 / 1.56 & 5\,V system rail ($\rho{=}\MetricThorFiveVoltPowerRho$); near idle \\
    AGX Thor (\texttt{INA238 VIN}, board in.)\textsuperscript{\ddag} & 216 / 216 & 35.54 / 26.89 & 8.49 / 5.45 & RMSE \MetricThorAllRmse\,W, $\rho{=}\MetricThorVinPowerRho$ \\
    \midrule
    3090 Ti AccelWattch Transfer (Pre-Warmed L2) & 4 / 4 & 0.82 / --- & 4.02\% (vs.\ \MetricSharedXml\% XML) & Published AccelWattch XML vs.\ \PowerName{} \\
    3090 Ti AccelWattch / G-Power Set & 18 / 12 sim & 13.57 / 7.40 & 17.09 / 10.12 & Common \MetricRtxThreeZeroLiteratureSimPoints{} HW-cnt.\ \MetricRtxThreeZeroLiteratureCommonNcu\%; \MetricLiteratureKernelsLow--\MetricLiteratureKernelsHigh{} lit.\ target \\
    4090 AccelWattch / G-Power Set & 13 / 10 sim & 14.16 / 13.49 & 12.52 / 8.04 & Common \MetricRtxFourZeroLiteratureSimPoints{} HW-cnt.\ \MetricRtxFourZeroLiteratureCommonNcu\%; G-Power (published fig., distinct kernels) $\sim\MetricGPowerLiteratureError\%$ \\
    \bottomrule
  \end{tblr}
  \par\vspace{2pt}
  \raggedright\scriptsize\textsuperscript{\ddag}Thor VIN full simulation (MAPE, RMSE, $\rho$) covers 144 multi-impl.\ (\MetricThorMultiPower\%, \MetricThorMultiRmse\,W, \MetricThorMultiRho) and 72 fixed-kernel (\MetricThorFixedPower\%, \MetricThorFixedRmse\,W, \MetricThorFixedRho) points on one config. Ref.-clock HW-counter reuse covers \MetricAOneHundredNcuReuse/\MetricAHundredParetoPoints{} (A100), \MetricRtxThreeZeroNcuReuse/\MetricRtxThreeZeroPowerPoints{} (3090~Ti), \MetricRtxFourZeroNcuReuse/\MetricRtxFourZeroPowerPoints{} (4090), \MetricBlackwellNcuReuse/\MetricBlackwellPowerPoints{} (5090), and \MetricThorNcuReferencePoints/\MetricThorPowerPoints{} (Thor) points; A100/5090 reuse prior-card voltage ratios. Literature subsets keep steady kernels (duty cycle $\ge 0.99$) within timeout.
\end{table*}

%% file: tables/tab_pareto_summary.tex
\begin{table*}[t]
  \centering
  \caption{Selected Frontiers Compared With Silicon (Thor VIN). F1, ADRS, and HV Coverage Are Fractions.}
  \label{tab:pareto-summary}
  \scriptsize
  \begin{tblr}{
    width = \textwidth,
    colspec = {X[1.24,l,m] X[0.94,l,m] X[0.66,c,m] X[1.28,r,m] X[1.28,r,m] X[1.28,r,m] X[0.52,r,m]},
    row{1} = {font=\bfseries},
    rowsep = 0.7pt,
    colsep = 2.5pt,
  }
    \toprule
    Platform & Workload Family & Estimator / Pts & F1 ($P,T$ / $E,T$) & \acrshort{adrs} ($P,T$ / $E,T$) & \acrshort{hv} Cov.\ ($P,T$ / $E,T$) & \acrshort{edp} Reg.\ (\%) \\
    \midrule
    A100 PCIe 40\,GB & GEMM & HW-cnt.\ (30) & \textbf{1.000} / \textbf{1.000} & 0.090 / 0.094 & \textbf{1.000} / \textbf{1.000} & \textbf{0.00} \\
    A100 PCIe 40\,GB & GEMM & Full sim.\ (30) & 0.909 / \textbf{1.000} & 0.076 / 0.034 & \textbf{1.000} / \textbf{1.000} & \textbf{0.00} \\
    A100 PCIe 40\,GB & 2-D Stencil & HW-cnt.\ (24) & 0.957 / 0.667 & 0.130 / 0.183 & \textbf{1.000} / \textbf{1.000} & 1.05 \\
    A100 PCIe 40\,GB & 2-D Stencil & Full sim.\ (24) & 0.632 / 0.400 & 0.086 / \textbf{0.025} & 0.992 / 0.980 & 1.05 \\
    \midrule
    RTX 3090 Ti & GEMM & HW-cnt.\ (50) & 0.933 / \textbf{1.000} & 0.126 / 0.223 & \textbf{1.000} / \textbf{1.000} & \textbf{0.00} \\
    RTX 3090 Ti & GEMM & Full sim.\ (50) & 0.786 / \textbf{1.000} & 0.150 / 0.349 & \textbf{1.000} / \textbf{1.000} & \textbf{0.00} \\
    RTX 3090 Ti & 2-D Stencil & HW-cnt.\ (40) & 0.895 / 0.571 & 0.064 / 0.138 & \textbf{1.000} / \textbf{1.000} & 2.36 \\
    RTX 3090 Ti & 2-D Stencil & Full sim.\ (40) & 0.810 / 0.571 & 0.093 / 0.115 & \textbf{1.000} / \textbf{1.000} & 1.42 \\
    \midrule
    RTX 4090 & GEMM & HW-cnt.\ (30) & \textbf{1.000} / \textbf{1.000} & 0.109 / 0.163 & \textbf{1.000} / \textbf{1.000} & \textbf{0.00} \\
    RTX 4090 & GEMM & Full sim.\ (30) & 0.941 / \textbf{1.000} & 0.112 / 0.215 & 0.997 / \textbf{1.000} & \textbf{0.00} \\
    RTX 4090 & 2-D Stencil & HW-cnt.\ (24) & 0.952 / 0.500 & 0.139 / 0.261 & \textbf{1.000} / \textbf{1.000} & \textbf{0.00} \\
    RTX 4090 & 2-D Stencil & Full sim.\ (24) & 0.947 / 0.000 & 0.135 / 0.205 & 0.997 / 0.981 & 11.93 \\
    \midrule
    RTX 5090 & GEMM & HW-cnt.\ (30) & \textbf{1.000} / 0.667 & 0.088 / 0.171 & \textbf{1.000} / \textbf{1.000} & \textbf{0.00} \\
    RTX 5090 & GEMM & Full sim.\ (30) & 0.857 / 0.667 & 0.107 / 0.134 & \textbf{1.000} / \textbf{1.000} & \textbf{0.00} \\
    RTX 5090 & 2-D Stencil & HW-cnt.\ (24) & \textbf{1.000} / 0.800 & 0.122 / 0.185 & \textbf{1.000} / \textbf{1.000} & \textbf{0.00} \\
    RTX 5090 & 2-D Stencil & Full sim.\ (24) & 0.667 / 0.000 & 0.113 / 0.171 & 0.978 / 0.925 & 45.50\textsuperscript{*} \\
    \midrule
    AGX Thor (\texttt{INA238 VIN}) & GEMM & HW-cnt.\ (80) & 0.903 / 0.667 & 0.212 / 0.382 & \textbf{1.000} / 0.994 & 0.59 \\
    AGX Thor (\texttt{INA238 VIN}) & GEMM & Full sim.\ (80) & 0.720 / 0.667 & 0.093 / 0.079 & 0.998 / 0.997 & \textbf{0.00} \\
    AGX Thor (\texttt{INA238 VIN}) & 2-D Stencil & HW-cnt.\ (64) & 0.545 / 0.667 & 0.436 / 0.996 & 0.978 / 0.995 & 1.09 \\
    AGX Thor (\texttt{INA238 VIN}) & 2-D Stencil & Full sim.\ (64) & 0.519 / 0.667 & 0.136 / 0.176 & 0.993 / 0.999 & \textbf{0.00} \\
    AGX Thor (\texttt{INA238 VIN}) & 4 Fixed Kernels (3 Tasks) & HW-cnt.\ (72) & 0.467--0.966\,/\,0.500--0.857 & 0.032--0.339\,/\,0.058--0.580 & 0.951--1.000\,/\,0.978--1.000 & 0.00--0.74 \\
    AGX Thor (\texttt{INA238 VIN}) & 4 Fixed Kernels (3 Tasks) & Full sim.\ (72) & 0.571--0.828\,/\,0.500--0.857 & 0.058--0.104\,/\,0.042--0.212 & 0.997--0.999\,/\,0.992--1.000 & 0.00--4.39 \\
    \bottomrule
  \end{tblr}
  \par\vspace{1pt}
  \raggedright\scriptsize\textsuperscript{*}On RTX~5090, \MetricBlackwellStencilClockRelaxed/\MetricBlackwellStencilTotal{} stencil points fell \MetricBlackwellStencilFreqDropLow--\MetricBlackwellStencilFreqDropHigh\% below requested clock (retained at $\ge\MetricBlackwellStencilClockMin\%$ steady clock); \SI{\MetricBlackwellStencilTick}{\micro\second} burst-period quantization and opposing relative timing errors widen minimum-\acrshort{edp} regret while preserving \MetricBlackwellStencilHv\% \acrshort{hv} (\Cref{sec:eval-pareto}).
\end{table*}

%% file: sections/09-conclusion.tex
\section{Conclusion}
\label{sec:conclusion}

\SysName{} calibrates timing and event energies via isolated microbenchmarks and uses their dependencies to limit replay. Across five \glspl{gpu}, offset-corrected primary-suite per-kernel timing error stays below \SI{\MetricTimingCeiling}{\percent} without application fitting, and selected designs recover at least \SI{\MetricDseHvLow}{\percent} of measured energy--latency hypervolume. Two broader findings guide calibration: fixing one mechanism can unmask a compensating bias elsewhere, so temporary application-error rises warrant diagnosis before reverting a verified change; and on unified-memory systems, even accurate core power can pick inefficient designs when memory and board losses shift the optimum.

Future work will target concurrent launches, thermal throttling, heavy CPU writes, and tensor memory accelerator and \gls{clc} instrumentation. We plan to release the microbenchmarks, dependency graph, opcode filter, and calibration records upon publication.

%% file: main.bbl
\begin{thebibliography}{10}
\providecommand{\url}[1]{#1}
\csname url@samestyle\endcsname
\providecommand{\newblock}{\relax}
\providecommand{\bibinfo}[2]{#2}
\providecommand{\BIBentrySTDinterwordspacing}{\spaceskip=0pt\relax}
\providecommand{\BIBentryALTinterwordstretchfactor}{4}
\providecommand{\BIBentryALTinterwordspacing}{\spaceskip=\fontdimen2\font plus
\BIBentryALTinterwordstretchfactor\fontdimen3\font minus
  \fontdimen4\font\relax}
\providecommand{\BIBforeignlanguage}[2]{{%
\expandafter\ifx\csname l@#1\endcsname\relax
\typeout{** WARNING: IEEEtran.bst: No hyphenation pattern has been}%
\typeout{** loaded for the language `#1'. Using the pattern for}%
\typeout{** the default language instead.}%
\else
\language=\csname l@#1\endcsname
\fi
#2}}
\providecommand{\BIBdecl}{\relax}
\BIBdecl

\bibitem{neusight}
S.~Lee, A.~Phanishayee, and D.~Mahajan, ``{NeuSight}: Forecasting {GPU}
  performance for deep learning training and inference,'' in \emph{Proc.
  ASPLOS}, 2025.

\bibitem{energaizer}
K.~Lee \emph{et~al.}, ``{EnergAIzer}: Fast and accurate {GPU} power estimation
  framework for {AI} workloads,'' in \emph{Proc. ISPASS}, 2026, pp. 435--447.

\bibitem{flashgpusim}
S.~Yu \emph{et~al.}, ``{FlashGPU-sim}: Enabling {GPU} modeling for modern
  architectures and {AI} workloads,'' in \emph{Proc. MICRO}, 2026,
  arXiv:2609.15311.

\bibitem{gputilesim}
Y.~Ding \emph{et~al.}, ``{GPU-Tile-Sim}: A tile-centric {GPU} simulation
  framework for {LLM} hardware-software co-design,'' in \emph{Proc. MICRO},
  2026, arXiv:2607.11262.

\bibitem{khairy2020accelsim}
M.~Khairy \emph{et~al.}, ``{Accel-Sim}: An extensible simulation framework for
  validated {GPU} modeling,'' in \emph{Proc. ISCA}, 2020.

\bibitem{accelsim2}
J.~Pan \emph{et~al.}, ``Architecting the next generation of asynchronous,
  distributed {GPUs} for the {AI} era,'' 2026, arXiv:2608.22602.

\bibitem{accelsimj2025}
T.~Huang \emph{et~al.}, ``Repurpose {Accel-Sim} for next generation {NVIDIA
  Jetson GPU} architectural design,'' in \emph{Proc. ISLPED}, 2025.

\bibitem{moderngpu2025}
R.~Huerta \emph{et~al.}, ``Dissecting and modeling the architecture of modern
  {GPU} cores,'' in \emph{Proc. MICRO}, 2025.

\bibitem{kandiah2021accelwattch}
V.~Kandiah \emph{et~al.}, ``{AccelWattch}: A power modeling framework for
  modern {GPUs},'' in \emph{Proc. MICRO}, 2021.

\bibitem{grauer2012polybench}
S.~Grauer-Gray \emph{et~al.}, ``Auto-tuning a high-level language targeted to
  {GPU} codes,'' in \emph{Proc. InPar}, 2012, pp. 1--10.

\bibitem{che2009rodinia}
S.~Che \emph{et~al.}, ``{Rodinia}: A benchmark suite for heterogeneous
  computing,'' in \emph{Proc. IISWC}, 2009, pp. 44--54.

\bibitem{gpower}
Q.~Zhang \emph{et~al.}, ``{G-Power}: Architecture-level {GPU} power modeling
  with aggregated knowledge foundations from known {GPUs},'' in \emph{Proc.
  DAC}, 2026, pp. 1--7.

\bibitem{powertrain2024}
{Prashanthi S. K.} \emph{et~al.}, ``{PowerTrain}: Fast, generalizable time and
  power prediction models to optimize {DNN} training on accelerated edges,''
  \emph{Future Gener. Comput. Syst.}, vol. 161, pp. 329--344, 2024.

\bibitem{photon2023}
C.~Liu, Y.~Sun, and T.~E. Carlson, ``{Photon}: A fine-grained sampled
  simulation methodology for {GPU} workloads,'' in \emph{Proc. MICRO}, 2023,
  pp. 1227--1241.

\bibitem{gpgpusim2009}
A.~Bakhoda \emph{et~al.}, ``Analyzing {CUDA} workloads using a detailed {GPU}
  simulator,'' in \emph{Proc. ISPASS}, 2009.

\bibitem{mgpusim2019}
Y.~Sun \emph{et~al.}, ``{MGPUSim}: Enabling multi-{GPU} performance modeling
  and optimization,'' in \emph{Proc. ISCA}, 2019.

\bibitem{hong2009}
S.~Hong and H.~Kim, ``An analytical model for a {GPU} architecture with
  memory-level and thread-level parallelism awareness,'' in \emph{Proc. ISCA},
  2009.

\bibitem{roofline2009}
S.~Williams, A.~Waterman, and D.~Patterson, ``{Roofline}: An insightful visual
  performance model for multicore architectures,'' \emph{Commun. ACM}, vol.~52,
  no.~4, pp. 65--76, 2009.

\bibitem{paleo2017}
H.~Qi, E.~R. Sparks, and A.~Talwalkar, ``{Paleo}: A performance model for deep
  neural networks,'' in \emph{Proc. ICLR}, 2017.

\bibitem{habitat2021}
G.~X. Yu \emph{et~al.}, ``{Habitat}: A runtime-based computational performance
  predictor for deep neural network training,'' in \emph{Proc. USENIX ATC},
  2021.

\bibitem{gpuwattch2013}
J.~Leng \emph{et~al.}, ``{GPUWattch}: Enabling energy optimizations in
  {GPGPUs},'' in \emph{Proc. ISCA}, 2013.

\bibitem{mcpat2009}
S.~Li \emph{et~al.}, ``{McPAT}: An integrated power, area, and timing modeling
  framework for multicore and manycore architectures,'' in \emph{Proc. MICRO},
  2009.

\bibitem{stratton2012parboil}
J.~A. Stratton \emph{et~al.}, ``{Parboil}: A revised benchmark suite for
  scientific and commercial throughput computing,'' Univ. of Illinois at
  Urbana-Champaign, Tech. Rep. IMPACT-12-01, 2012.

\bibitem{che2013pannotia}
S.~Che \emph{et~al.}, ``{Pannotia}: Understanding irregular {GPGPU} graph
  applications,'' in \emph{Proc. IISWC}, 2013, pp. 185--195.

\bibitem{thakkar2023cutlass}
V.~Thakkar \emph{et~al.}, ``{CUTLASS}: {CUDA C++} template library for linear
  algebra,'' \url{https://github.com/NVIDIA/cutlass}, 2023.

\bibitem{deepbench2016}
{Baidu Research}, ``{DeepBench}: Benchmarking deep learning operations on
  different hardware,'' \url{https://github.com/baidu-research/DeepBench},
  2016.

\bibitem{zitzler1999multiobjective}
E.~Zitzler and L.~Thiele, ``Multiobjective evolutionary algorithms: A
  comparative case study and the strength {Pareto} approach,'' \emph{IEEE
  Trans. Evol. Comput.}, vol.~3, no.~4, pp. 257--271, 1999.

\bibitem{palermo2009respir}
G.~Palermo, C.~Silvano, and V.~Zaccaria, ``{ReSPIR}: A response surface-based
  {Pareto} iterative refinement for application-specific design space
  exploration,'' \emph{IEEE Trans. Comput.-Aided Design Integr. Circuits
  Syst.}, vol.~28, no.~12, pp. 1816--1829, 2009.

\end{thebibliography}
